\RequirePackage{fix-cm}
\documentclass[aos]{imsart}

\RequirePackage{amsthm,amsmath,amsfonts,amssymb,booktabs,graphicx,array}
\RequirePackage{float}
\RequirePackage[authoryear]{natbib}
\RequirePackage[hidelinks,bookmarksdepth=3]{hyperref}
\AtBeginDocument{\lefthyphenmin=2 \righthyphenmin=3}

\DeclareMathSizes{8}{8}{7}{6}
\DeclareMathSizes{9}{9}{7.5}{6.5}
\DeclareMathSizes{10}{10}{8}{6.5}
\DeclareMathSizes{10.95}{10.95}{8.5}{6.75}
\DeclareMathSizes{11}{11}{8.5}{6.75}

\startlocaldefs
\theoremstyle{plain}
\newtheorem{theorem}{Theorem}
\newtheorem{corollary}{Corollary}
\newtheorem{proposition}{Proposition}
\theoremstyle{definition}
\newtheorem{assumption}{Assumption}
\newtheorem{remark}{Remark}
\endlocaldefs

\newcommand{\supnum}[1]{\ifcsname supplementnumber#1\endcsname\csname supplementnumber#1\endcsname\else\PackageError{paper4}{Missing cross-document label #1}{Rebuild the number maps}\fi}
\expandafter\def\csname supplementnumbercor:nat-exponent-information\endcsname{S14}
\expandafter\def\csname supplementnumbercor:nat-growing-calibration\endcsname{S13}
\expandafter\def\csname supplementnumbereq:nat-coarse-far-upper\endcsname{S83}
\expandafter\def\csname supplementnumbereq:nat-coarse-joint\endcsname{S92}
\expandafter\def\csname supplementnumbereq:nat-coarse-uniform-far-lower\endcsname{S93}
\expandafter\def\csname supplementnumbereq:nat-growing-best-risk\endcsname{S63}
\expandafter\def\csname supplementnumbereq:nat-growing-dose-beta\endcsname{S78}
\expandafter\def\csname supplementnumbereq:nat-narrow-diameter\endcsname{S82}
\expandafter\def\csname supplementnumbereq:nat-selected-gap-moment\endcsname{S44}
\expandafter\def\csname supplementnumbereq:policy-native-envelope-moment\endcsname{S42}
\expandafter\def\csname supplementnumbereq:policy-nonradial-tie\endcsname{S248}
\expandafter\def\csname supplementnumberlem:nat-individual-geometry-expanded\endcsname{S4}
\expandafter\def\csname supplementnumberlem:nat-small-shape-selected\endcsname{S15}
\expandafter\def\csname supplementnumberlem:policy-native\endcsname{S4}
\expandafter\def\csname supplementnumberprop:nat-growing-radius\endcsname{S12}
\expandafter\def\csname supplementnumberprop:nat-log-tail-stability\endcsname{S16}
\expandafter\def\csname supplementnumberprop:nat-one-center\endcsname{S6}
\expandafter\def\csname supplementnumbersupp:critical-fixed-law\endcsname{S3.12.2}
\expandafter\def\csname supplementnumbersupp:five-derivations\endcsname{S3.10}
\expandafter\def\csname supplementnumbersupp:gaussian-benchmarks\endcsname{S2}
\expandafter\def\csname supplementnumbersupp:nat-beta-lower\endcsname{S3.5}
\expandafter\def\csname supplementnumbersupp:nat-coarse-lower\endcsname{S3.7}
\expandafter\def\csname supplementnumbersupp:nat-directional-calibration\endcsname{S3.11}
\expandafter\def\csname supplementnumbersupp:nat-experiment\endcsname{S3.1}
\expandafter\def\csname supplementnumbersupp:nat-log-tail\endcsname{S4}
\expandafter\def\csname supplementnumbersupp:nat-one-center\endcsname{S3.3}
\expandafter\def\csname supplementnumbersupp:policy-critical-mass\endcsname{S5.8}
\expandafter\def\csname supplementnumbersupp:policy-statements\endcsname{S5.1}
\expandafter\def\csname supplementnumbersupp:weak-variance\endcsname{S3.12}
\expandafter\def\csname supplementnumberthm:policy-learning\endcsname{S17}

\begin{document}

\begin{frontmatter}
\title{\texorpdfstring{Inference on Winners with Hidden Risk-Taking: Stage Records and Reference Data}{Inference on Winners with Hidden Risk-Taking: Stage Records and Reference Data}}
\runtitle{Winners with hidden risk-taking}

\begin{aug}
\author[A]{\fnms{Bolun}~\snm{Qu}\ead[label=e1]{bolun.qu@monash.edu}}
\author[A]{\fnms{Erniel B.}~\snm{Barrios}\ead[label=e2]{erniel.barrios@monash.edu}}
\author[B]{\fnms{Eu-Gene}~\snm{Siew}\ead[label=e3]{siew.eu-gene@monash.edu}}
\author[A]{\fnms{How Chinh}~\snm{Lee}\ead[label=e4]{lee.howchinh@monash.edu}}
\runauthor{B. Qu et al.}
\thankslabel[c]{e3}
\thankslabel[d]{e4}

\address[A]{Department of Econometrics and Business Statistics,
Monash University Malaysia\printead[presep={,\\}]{e1,e2,e4}}

\address[B]{Department of Accounting,
Monash University Malaysia\printead[presep={,\\}]{e3}}
\end{aug}

\begin{abstract}
Interim standings can change contestants' second-stage risk-taking. When these
choices go unrecorded, which scores support inference on the winner's quality? Each
contestant's quality is its expected final total before play. We require
confidence sets with at least nominal coverage conditional on each contestant
winning, uniformly over qualities and admissible mechanisms. Consider a
three-contestant Gaussian benchmark with power-law costs, forecast variance
\(s=3\) and mean-preserving variance responses. Let \(H\) bound the winner's
quality shortfall from the best. At fixed confidence, exact interim gaps and
final totals yield minimax conditional expected Lebesgue measure of order
\(1+H\) for any number of reference contests. With the benchmark mechanism
known, the gaps determine response probabilities, yet adding one contestant's
interim score gives constant order.
With that score and an unknown mechanism, the order
is \(1+H/\sqrt{R+1}\) when \(R\) independent reference contests with known
zero qualities record gaps, actions and high-action second-stage scores. In
the Gaussian model on a specified parameter rectangle, an interval based on
response-corrected stage contrasts attains this minimax rate without knowing
\(H\) for every fixed field size \(K\ge3\). All three-contestant rates extend
to a class of dependent actions and non-Gaussian joint errors.
\end{abstract}
\end{frontmatter}

\section{Introduction}
\label{sec:introduction}
Consider an annual contest among three mutual funds in the same style
category. The fund with the highest full-year log return wins.
Suppose a midyear leaderboard lists only the exact log-return gaps from
the leader. In the tournament model of
\citet{ChenHughsonStoughton2025_StrategicTournaments}, the leader may
continue taking high risk in the second half with a narrow lead and cut
risk to protect a sufficiently large lead. An analyst uses the
leaderboard and full-year log returns to construct a confidence set
for the winner's quality, the precontest mean of its full-year log return.
Adding the leader's midyear log return lets the analyst reconstruct both
half-year returns for every fund. At the known-mechanism Gaussian benchmark
of Theorem~\ref{thm:natural-coarse}, retaining this entry keeps the minimax
expected measure conditional on the winner label bounded. Without this entry, the same
quantity grows linearly with the largest allowed difference in expected log
return between the best fund and the winner.

The coarse archive consists of the exact interim gaps and final
totals. The full archive adds the common interim level, equivalently
one labeled interim score in levels, and thus determines both stage
scores. Given the response mechanism, both records determine the response
probabilities in our model. Can independent contests used to learn the
mechanism recover the precision lost by deleting the interim level?

For each contestant we require a confidence set covering its quality
with probability at least \(1-\alpha\) conditional on that contestant winning
\citep{AKM2024_InferenceOnWinners}. Honesty means that coverage holds
uniformly over qualities and mechanisms \citep{Li1989_Honest}. Risk is
conditional expected Lebesgue measure
\citep{Pratt1961_Length,EvansHansenStark2005_Confidence}.

Marginal guarantees average coverage over the winning label
\citep{AKM2024_InferenceOnWinners,ZrnicFithian2025_ZoomCorrection}.
In our Gaussian model, a fixed-width interval about the winning total
attains marginal coverage. This guarantee permits zero conditional
coverage when a label whose winning probability is at most \(\alpha\)
wins \citep[Sections~2.2--2.3]{NeufeldPerryWitten2026_Review}.

Responses to interim rankings have been studied in funds and tournaments
\citep{BrownHarlowStarks1996_Tournaments,ChevalierEllison1997_RiskTaking,GenakosPagliero2012_InterimRank}.
Empirical conclusions depend on how risk is measured
\citep{Busse2001_Tournaments}. Riskier play can improve the chance
of winning in winner-take-all contests
\citep{GabaTsetlinWinkler2004_Variability,Hvide2002_TournamentRisk},
and laggards can choose riskier strategies in dynamic models
\citep{Cabral2003_Variance,AndersonCabral2007_GoForBroke}.

In our rank-order tournament model \citep{LazearRosen1981_Tournaments},
the two stages have known, equal shares of each contestant's mean.
A high action raises the second-stage noise variance from one to \(v\)
while preserving the stage mean. After interim scoring, a contestant
takes this action when the gain in its public forecast win probability
is at least its private cost. The forecast uses a prespecified variance
\(s\), and the cost distribution function is \(c^\beta\) on \([0,1]\).
The cost exponent and the actual high-action variance form the
mechanism \((\beta,v)\). The highest two-stage total wins.

Theorem~\ref{thm:natural-coarse} separates the cost of deleting the
common level from the cost of learning the response mechanism for three
contestants with forecast variance \(s=3\) and power-law costs. Let \(H\)
bound the winner's quality shortfall or the range of qualities. At fixed
confidence the coarse minimax risk is of order \(1+H\) for every number
of reference contests, even with a known mechanism and observed evaluation
actions. Retaining the level gives constant order at the known Gaussian
benchmark \((\beta,v)=(1/2,3)\). If the mechanism is unknown, \(R\)
independent reference contests with known zero qualities give order
\(1+H/\sqrt{R+1}\) when they record interim gaps, actions and high-action
second-stage scores. The orders hold at a common Gaussian truth with
shortfall \(H\). For large \(H\), the full record attains the
known-mechanism order once \(R+1\) is at least of order \(H^2\). These orders extend to
the dependent actions and joint error laws in part~(b). Outside that
class, even smooth sub-Gaussian second-stage errors arbitrarily close to Gaussian
in total variation can give infinite risk.

Without responses, Gaussian scores independent across stages and
contestants give infinite conditional expected measure even with full
records when the mean shares are proportional to the stage variances
(Section~\ref{sec:obstruction}). A high action breaks that proportionality.
With independent Gaussian stage errors and an action profile fixed before scoring, a high-action
contestant's stage contrast is unbiased for its quality and independent
of all final totals. Responses to interim scores reweight this contrast
among winners. We use the stage scores to select between two centers,
one of which corrects the contrast for this reweighting. For an unknown
mechanism we take the range of the selected center over a confidence
region from the reference contests and enlarge it by a fixed radius.
For every fixed \(K\ge3\) in the Gaussian model of
Theorem~\ref{thm:natural-full}, the resulting interval attains the
full-record order under Assumption~\ref{ass:natural-rectangle} without using
the winner's shortfall or its bound.

For three contestants with a known mechanism and known forecast variance
\(s>1\), full-record minimax risk stays bounded as \(H\) grows exactly
when the actual high-action variance exceeds a cutoff depending on
\(\beta\) and \(s\) (Theorem~\ref{thm:natural-threshold}). This criterion
holds at each fixed independent error law with two-sided Gaussian density
bounds and in the worst case over the joint error class. For growing \(K\),
the coarse-record upper bound in the Gaussian benchmark includes an
additional term of order \(H/K^2\)
(Theorems~\ref{thm:natural-dimension}--\ref{thm:natural-coarse-many}).
Proposition~\ref{prop:natural-cost-shape} treats cost tails.
Section~\ref{sec:policy-learning} studies uncertainty about the forecast
rule. We refer to contestants as units below. The appendix proves
the three-contestant Gaussian comparison in
Theorem~\ref{thm:natural-coarse}(a) at fixed confidence and
Proposition~\ref{prop:classical-obstruction}(iii). The complete
proofs and further technical results are in a separate supplement
\citep{QuEtAl2026_StageRecordsProofs} omitted from this arXiv version.

\subsection{Related work}
\citet{AKM2024_InferenceOnWinners} allow the selection and target
statistics to coincide (\(X=Y\), Section~III.B) and study coverage
conditional on the winner's identity (Section~IV). They also give
hybrid intervals with unconditional coverage (Section~V.B).
We compare what two archives reveal about the winner's quality
when hidden responses change the law of the final totals.
\citet[Theorems~1--2 and Corollary~1]{HoffTokdar2025_Winners}
give infinite expected width with exact selective coverage or with additional conditioning on the competitors' values. For nominal
winner-label coverage, their Theorem~3 in arXiv version~1 treats two equal-variance groups,
location-equivariant rules and equal means. They expect extensions
to more groups and to unequal variances, and raise the possibility
of a result for non-equivariant rules. With Gaussian final scores alone,
Proposition~\ref{prop:classical-obstruction}(iii) gives every honest set
a conditional measure tail of at least \(c/x\) for large \(x\) at each mean
vector, provided the winning-gap covariance is nonsingular and the
winner's score has nonzero covariance with some winning gap. For independent Gaussian scores of known positive variances, every
covariance \(a_i\) of the winner's score with a winning gap equals
the winner's variance. Thus part~(iii) of
Proposition~\ref{prop:classical-obstruction} answers their questions for any finite number of groups, allowing
unequal variances and non-equivariant sets. The bound locates
large-measure events near ties. The same proposition
classifies linear records with additive noise. The classical truncated-normal
interval attains the matching \(O(1/x)\) tail
\citep{LeeSunSunTaylor2016_PostSelectionLasso}.
\citet{KivaranovicLeeb2021_ConditionalLength} analyze its length.

In two-stage selected-mean estimation the interim stage selects
the target \citep{CohenSackrowitz1989_TwoStage,BowdenGlimm2008_SelectedMeans}.
\citet[Sections~4.1 and~4.3]{LiEtAl2026_SubpopulationSelect}
give intervals conditional on a prespecified interim enrichment
decision. \citet{FreidlingZhaoGao2026_AdaptiveRandomization}
use observed assignments and known assignment probabilities
for conditional randomization. In our setting the interim
stage triggers a hidden response and the final totals select the winner.
In the location-invariant experiment of \citet[Theorem~3.7]{ChenAndrews2026_AdaptiveConditional},
the target is chosen before the last batch. With positive allocations, a
weighted scalar from earlier batches and the last-batch means are sufficient
given the stopping time and earlier contrasts. Here the final totals select
the winner. At the three-unit Gaussian benchmark with a known mechanism and
fixed confidence, deleting the common interim level while retaining all gaps
and final totals raises minimax risk from constant order to order \(1+H\)
(Theorem~\ref{thm:natural-coarse}(a)).
\citet{HeitjanRubin1991_CoarsenedData} give conditions for ignoring
stochastic coarsening in likelihood and Bayesian inference. Here the
projection is fixed, so the risk increase measures the cost of the
discarded level under the same winner-conditional coverage requirement.

Randomization and information splitting preserve information after
selection \citep{TianTaylor2018_RandomizedResponse,GarciaRasinesYoung2023_Splitting,KivaranovicLeeb2024_LengthBound}.
\citet[Proposition~3]{GarciaRasinesYoung2023_Splitting} give an
infinite-mean length result for a residual-conditioned carving interval
with selection on a data split and at least one finite truncation
endpoint. Our Gaussian comparison conditions only on the winner label,
and its lower bounds apply to every honest confidence set.
\citet{BakshiGaoGaoPanigrahi2026_FlexibleWinners} obtain conditional
inference after selecting \(k\) winners by a randomized rule.
\citet{PerryWitten2026_RandomizedPValues} study selection on randomized
$p$-values. With independent observations from a monotone likelihood
ratio family, \citet[Section~3.1.1]{Sood2024_SelectivePValues} constructs
confidence regions for the winning parameter conditional on the index of
the smallest one-sided $p$-value. For Gaussian scores with a common known
variance, the largest score has the smallest $p$-value whenever all means
are tested against the same threshold. The two-sided interval in Sood's Appendix~A.7
therefore has infinite conditional expected length at every mean vector
by Proposition~\ref{prop:classical-obstruction}(iii). Data fission and thinning construct
independent or tractably related parts
\citep{LeinerEtAl2025_DataFission,NeufeldEtAl2024_DataThinning}.
An analogous separation holds in the Gaussian law with actions fixed
before scoring, where a high-action unit's stage contrast is independent of
the final totals. The proof controls how actual response probabilities
reweight that contrast among winners.

Selective inference restricts the sampling law to the selection event
\citep{FithianSunTaylor2014_OptimalInference,LeeSunSunTaylor2016_PostSelectionLasso}.
When this event has no tractable description,
\citet{LiuMarkovicTaylor2023_BlackBox} estimate selection probabilities
by rerunning the selection algorithm on bootstrap samples.
\citet{AndrewsKasy2019_PublicationBias} use conditionally independent
replications to identify publication probabilities. Here the selection
rule is known. Reference contests inform the hidden response. \citet[Theorem~1]{Banerjee2026_Leakage} bounds marginal
noncoverage for the selected target. We require coverage at each
winner label. Related approaches include false coverage rate control
\citep{BenjaminiYekutieli2005_FCR}, locally simultaneous inference
\citep{ZrnicFithian2024_LocallySimultaneous} and inference after ranking
\citep{PetrouZeniouShaikh2026_AfterRanking}.
\citet{WangShah2020_RankingRatings} compare ordinal and numerical
information when ratings are miscalibrated.

In the fixed-\(K\) Gaussian benchmark, the calibration term is the
winner's quality shortfall times reference error of order
\((R+1)^{-1/2}\), analogous to the operator-error term in
\citet[Lemma~7.2]{HoffmannReiss2008_OperatorError}. The lower bounds use the idea of a modulus
\citep{Donoho1994_OptimalRecovery,CaiLow2004_Adaptation}: vary the target along paths while controlling the winner-conditioned mixture on the observed records. We turn
coverage along those paths into a measure bound using the Ghosh--Pratt
identity \citep{Ghosh1961_ShortestIntervals,Pratt1961_Length}.
The three-unit coarse-record lower bound translates the dominant
interim scores by a common amount, leaving their recorded contrasts
unchanged. Gaussian integration by parts gives the centering identity \citep{Stein1981_Mean}. For growing \(K\), shifting the winner's interim score bounds the tails without differentiating response probabilities at zero gains.
Diameter impossibility results address a different loss, which can
exceed measure by an arbitrarily large factor for disconnected sets
\citep{GleserHwang1987_Diameter,Dufour1997_Impossibility}.

\section{Gaussian winner inference with linear records}
\label{sec:obstruction}
With Gaussian final scores and no hidden responses, the value of an
additional record depends on its relation to the winning gaps.
Proposition~\ref{prop:classical-obstruction} classifies this dependence
and gives the no-response benchmark for Section~\ref{sec:natural-responses}.

\begin{proposition}[Gaussian scores with linear records]
\label{prop:classical-obstruction}
Fix \(0<\alpha<1\) and \(K\ge2\). Let \(X\sim N_K(\theta,\Sigma)\)
with known covariance \(\Sigma\) and \(\theta\in\mathbb R^K\).
For label \(j\), let \(N\) have columns \(n_i=e_j-e_i\) for \(i\ne j\).
Assume the gap covariance \(N^\top\Sigma N\) is positive definite.
An additional record, when available, is \(U=M\theta+\varepsilon\)
with known \(M\). The error \(\varepsilon\) is independent of \(X\)
and its law does not depend on \(\theta\). A bound \(b_\alpha<\infty\)
with \(\Pr(\|\varepsilon\|>b_\alpha)\le\alpha/4\) is known.
Put \(D=N^\top X\), \(D_{(1)}=\min_{i\ne j}D_i\), \(E_j=\{D_{(1)}>0\}\),
\(a_i=e_j^\top\Sigma n_i\), and \(B=M\Sigma N\) with columns \(B_i\).
With final scores alone, take \(B=0\).
Require \(\Pr_\theta(\theta_j\in C\mid E_j)\ge1-\alpha\) for every
\(\theta\) and each permitted noise law, allowing randomized and
non-equivariant sets with measurable membership graphs.

\begin{enumerate}
\item[(i)] If \(a^\top\) belongs to the row space of \(B\), a
fixed-width interval is available.
\item[(ii)] If the row-space condition fails and \(a_i=0\) whenever
\(B_i=0\), one interval has conditional expected length at most
\(C(1+\max_i\theta_i-\theta_j)\) at every truth and uses no \(H\).
Uniformly over noise laws with the stated \(b_\alpha\),
the conditional minimax expected measure at each law is of order
\(1+H\) when \(H\) bounds either \(\max_i\theta_i-\theta_j\) or
\(\max_i\theta_i-\min_i\theta_i\).
\item[(iii)] If some \(B_i=0\) and \(a_i\ne0\), every honest confidence set has infinite
conditional expected measure at every truth. At each \(\theta\),
there exist \(A,c,x_0>0\), independent of the confidence-set procedure and noise law, such that
\[
 \Pr_\theta\{\operatorname{Leb} C>x,\ 0<D_{(1)}\le A/x\mid E_j\}
 \ge c/x \qquad (x\ge x_0).
\]
One honest interval based on \(X\) alone attains an \(O(x^{-1})\)
width tail at each truth. Its widths greater than \(x\) occur
only when \(D_{(1)}\le A'/x\), for a fixed \(A'\) and all large \(x\).
\end{enumerate}
\end{proposition}

Along the mean-shift direction \(\Sigma n_i\), the target moves by
\(a_i\) and the auxiliary mean moves by \(B_i\). In case (iii), one such
shift moves the target while leaving the auxiliary mean fixed. A jointly Gaussian
stage record with a linear mean and known parameter-independent
covariance has the stated form after subtracting its known linear
regression term in \(X\), using a pseudoinverse if needed.
The noise bound also permits discrete, heavy-tailed and noiseless records.
For \(\Sigma=I_3\) and winner label~1,
a single independent Gaussian measurement of \(\theta_2+\theta_3\),
\(\theta_2+2\theta_3\), or \(\theta_2\), at the same variance, gives
cases (i), (ii), and (iii), respectively. In case (ii) the interval
uses the record to cancel the selection shift along one gap. The
second-smallest gap controls the remaining shift and has an integrable
reciprocal. With \(B=0\), case (i) holds exactly when \(\Sigma_{jj}=\Sigma_{ji}\) for all \(i\ne j\). Otherwise case (iii) applies.
The matching tail in case (iii) uses truncated-normal inversion
\citep{LeeSunSunTaylor2016_PostSelectionLasso,KivaranovicLeeb2021_ConditionalLength}.
Appendix~\ref{app:hoff-tokdar} proves (iii).
The full supplement, Section~\supnum{supp:gaussian-benchmarks},
gives the proofs for (i) and (ii).

\paragraph*{Gaussian stages without responses}
Let \(Y_i,Z_i\) be independent Gaussian stages of variances \(a,b>0\)
and means \(\lambda\theta_i,(1-\lambda)\theta_i\), with
\(0<\lambda<1\), independent across units. Write
\(d=b\lambda-a(1-\lambda)\) and \(X_i=Y_i+Z_i\).
When \(d=0\), the residual \(Y-\lambda X\) is independent of \(X\)
and quality-free. This residual and any quality-free calibration
independent of \((Y,Z)\) can be treated as randomization. Proposition~\ref{prop:classical-obstruction}(iii)
with \(\Sigma=(a+b)I_K\) gives infinite conditional expected
measure at every truth and label even with both stage vectors.
When \(d\ne0\), the contrast \((bY_j-aZ_j)/d\) is Gaussian with
mean \(\theta_j\) and known variance \(ab(a+b)/d^2\), and is independent
of \(X\). Its ordinary interval has the required winner-label coverage.
A hidden response can create the same variance asymmetry while
changing the weights of stage contrasts among winners.

\paragraph*{A comparison with a positive response floor}
In the two-variance model of Section~\ref{sec:natural-responses} with
known \(v>1\), a known common positive lower bound on the probability
of the all-high profile given the interim scores gives fixed-width
inference on either archive.
The all-high Gaussian pivot transfers through a bounded density ratio.
Supplement Section~\supnum{supp:policy-critical-mass} gives the comparison
and examples with dependent actions and with a single responder.

\begin{remark}[Shared response probabilities]
\label{rem:shared-response}
For fixed \(K\ge3\) and known \(v>1\), let actions be independent given
the interim contrasts with a common known high-action probability
\(g\in(0,1)\). If \(g\) and \(1-g\) have bounded log variation on unit
balls, either archive permits uniformly bounded honest risk exactly when
\(g\) is bounded away from zero on contrasts with tied leaders.
The paragraph on response floors and public ties in Supplement
Section~\supnum{supp:policy-critical-mass}, including
(\supnum{eq:policy-nonradial-tie}), gives the counterexample without
log variation and the extensions to joint rules.
\end{remark}

\section{Stage records and calibration under hidden responses}
\label{sec:natural-responses}
With hidden variance responses, we compare what the stage records and
reference contests reveal about the winner's quality.

\subsection{The experiment, archives and calibration}
Fix \(K\ge3\), and let the primitive shocks and costs be mutually
independent. We set
\begin{equation}
Y_i=\theta_i/2+\epsilon_i,\qquad
Z_i=\theta_i/2+\sqrt{w_{A_i}}\zeta_i,\qquad X_i=Y_i+Z_i,
\quad w_L=1,\quad w_H=v,
\label{eq:natural-scores}
\end{equation}
where the shocks are independent standard normals,
\(\theta\in\mathbb R^K\), and the mechanism \(\eta=(\beta,v)\), a
nuisance parameter, lies in a known
compact rectangle \(\mathcal E=[\beta_-,\beta_+]\times[v_-,v_+]\)
satisfying Assumption~\ref{ass:natural-rectangle} below. Unit \(i\) has
interim score \(Y_i\), second-stage score \(Z_i\) and final total
\(X_i\); the quality \(\theta_i=\mathbb{E} X_i\) is split equally between the
stages, and the hidden action \(A_i\in\{L,H\}\) changes only the
variance of the second stage. Fixing every action at \(L\) before
either stage gives the homogeneous Gaussian experiment of
Section~\ref{sec:obstruction}. In that experiment the equal split
makes \(Y-X/2\) independent of \(X\) and free of \(\theta\) in
distribution. Under winner-label
honesty, every confidence set therefore has infinite conditional
expected measure at every truth, even with both stage scores.

With a unit prize for finishing first, the benefit of the high action is the increase in the
probability of winning. Units see the interim scores but not the
qualities, so this benefit is a forecast from the interim scores alone.
Write \(\phi_\Sigma\) for the centered Gaussian density with covariance
\(\Sigma\), and \(\phi_s\) in the scalar case with variance \(s\). Let
\begin{equation}
\Psi_s(i;y)=\int\phi_s(t-y_i)\prod_{k\ne i}\Phi(t-y_k)\,dt,
\qquad G_{i,s}(y)=[\Psi_s(i;y)-\Psi_1(i;y)]_+.
\label{eq:natural-gain}
\end{equation}
Here \(\Psi_s(i;y)\) is the probability that unit \(i\) finishes first
from interim scores \(y\) when the second-stage increment of unit \(i\) has
variance \(s\), each rival's has variance \(1\), and qualities are ignored.
Thus \(G_{i,s}(y)\) is the forecast gain in winning probability at
variance \(s\) with no rival response. We use \(s=3\) unless specified
otherwise and write \(G_i=G_{i,3}\) for that forecast. Unit \(i\) chooses
\(H\) when its private cost is at most \(G_i(Y)\). This is a threshold-crossing choice
\citep{McFadden1974_ConditionalLogit} with the gain as index and the
cost distribution as link. The cost has cumulative distribution function (CDF)
\(F_\beta(c)=\min\{c^\beta,1\}\) for \(c\ge0\). Consequently, given
\(Y\), actions are independent with probabilities
\(\Pr(A_i=H\mid Y)=G_i(Y)^\beta\); in particular, a smaller \(\beta\)
raises the response probability at each gain in \((0,1)\). All units
decide simultaneously before the future shocks. The individual cost
thresholds are behavioral primitives, with no equilibrium requirement.
The score law mixes over \(\{L,H\}^K\) with the profile probabilities
given \(Y\).

Three units are the smallest group in which all gains can be positive
at the same interim scores. With two units and signed interim lead \(d\),
the forecast win probabilities are \(\Phi(d/\sqrt{s+1})\) and
\(\Phi(d/\sqrt{2})\) at forecast variance \(s>1\) and unit variance,
respectively, so only a trailer has positive gain. With three units,
all three gains are positive at and near a three-way tie (Supplement
Section~\supnum{supp:weak-variance}).

The registered forecast is a public convention fixed before evaluation,
such as a table of gains at the specified variance \(s\), which need
not equal the actual high-action variance \(v\). For three units,
Theorem~\ref{thm:natural-threshold} allows any fixed, known \(s>1\).
At \(s=3\), a sufficient lead over all rivals gives zero gain and excludes the all-high profile. A unit trailing by \(d\) has gain at most \(e^{-d^2/8}\).
These small gains make the lower tail of the cost distribution relevant.
Section~\ref{sec:natural-robustness} relaxes the power-tail assumption.

\begin{assumption}[Mechanism rectangle]
\label{ass:natural-rectangle}
The rectangle \(\mathcal E\) has nondegenerate sides, contains
\((1/2,3)\) and satisfies
\(\beta_->0\), \(v_->15/(9-\beta_+)\) and \(\beta_+v_+(v_+-1)<12\); for
example \(\mathcal E_0=[.3,.7]\times[2.9,3.1]\) or
\([.01,1]\times[1.9,3.9]\).
\end{assumption}
The inequalities are used in three strict energy comparisons for
recovery (Supplement Lemma~\supnum{lem:nat-individual-geometry-expanded}).
At the dominant configurations for a winner with a large quality
shortfall, these inequalities ensure that a high-action winner trails
at the interim stage and a low-action winner ties no other low-action
unit in final score. The
calibration and logs-only lower bounds use the nondegenerate rectangle
and the point \((1/2,3)\).
The many-unit and five-unit results and the forecast-rule comparison
use the exponent and variance ranges of \(\mathcal E_0\). With known
\((\beta,s,v)\), full-record recovery holds for every fixed \(K\ge3\),
\(s\in[2.9,3.1]\) and \((\beta,v)\in\mathcal E_0\) (Supplement
Proposition~\supnum{prop:nat-one-center}).

Let \(P_K=I_K-\mathbf1\mathbf1^\top/K\),
\(L_Y=\mathbf1^\top Y/\sqrt K\), and
\(E_j=\{X_j>X_k\text{ for all }k\ne j\}\).
We call the statistic retained from a contest an archive: the coarse
archive is \((P_KY,X)\), and the full archive adds \(L_Y\) and thus
reconstructs \((Y,X)\). For each winner label, with the same calibration experiment, the
coarse archive is a deterministic function of the full archive and
therefore no more informative \citep{Blackwell1953_Equivalent}. Retaining the level cannot increase optimal risk under the same coverage and loss. By the same ordering, final totals alone have risk
at least the coarse risk. The coarse upper bounds use the exact interim
differences. Both archives hide evaluation actions
and costs.

Calibration uses \(R\) mutually independent reference contests,
independent of evaluation, with \(R\) a nonnegative integer. The panel
has known qualities \(\vartheta=0_K\). Baseline reference contests share
the evaluation response rule and parameters.
Proposition~\ref{prop:natural-calibration-drift} allows local parameter drift.
The retained logs \((P_KY_r,A_r)\) show how often units respond.
To learn \(v\), we also measure the high-action second-stage scores, which have known mean zero here, and retain
\begin{equation}
N_H=\sum_{r,i}\mathbf1\{A_{ri}=H\},\qquad
S_H=\sum_{r,i:A_{ri}=H}Z_{ri}^2.
\label{eq:natural-calibration}
\end{equation}
Under Gaussian shocks, conditional on the logs the measured scores
are independent \(N(0,v)\) and \(S_H/v\) has law \(\chi^2_{N_H}\).
The log law with a fixed forecast does not depend on \(v\),
so \((N_H,S_H)\) is sufficient for \(v\). With an unknown fixed panel,
every reference contest uses the same \(K\) units with a fixed,
unknown quality vector \(\vartheta\). Given the retained contrasts, each
high-action probability is still \(G_i(Y_r)^\beta\), so the same
exponent interval applies. The
variance interval uses the
within-unit centered sum
\(S_H'=\sum_i\sum_{r:A_{ri}=H}(Z_{ri}-\bar Z_{H,i})^2\) with
\(\nu=\sum_i(N_{H,i}-1)_+\) degrees of freedom, where \(N_{H,i}\) and
\(\bar Z_{H,i}\) are unit \(i\)'s high count and measured-score mean,
with empty groups omitted. Form \((\nu,S_H')\) before discarding
the unit labels
(Supplement Section~\supnum{supp:nat-experiment}).

Honesty, that is, uniform winner-label coverage, means
\begin{equation}
\Pr_{\theta,\eta}\{\theta_j\in C_{j,R}\mid E_j\}\ge1-\alpha
\quad(\theta\in\mathbb R^K,\ \eta\in\mathcal E,\ j=1,\ldots,K),
\label{eq:natural-honesty}
\end{equation}
where the probability includes calibration and any independent random
seed. Let \(\mathcal H^o_{K,R}\) consist of the confidence sets
satisfying \eqref{eq:natural-honesty} with membership jointly measurable
in the target value, archive \(o\), the calibration archive and that
seed. When part of \(\eta\) is known, coverage and risk range over
compatible mechanism values. In the logs-only design, the reference archive contains only the
interim contrasts and actions.

In the Gaussian model, let \(\widehat\jmath\) be the random winner.
The interval centered at \(X_{\widehat\jmath}\) with radius
\((1+\sqrt{v_+})\Phi^{-1}\{1-\alpha/(4K)\}\) covers
\(\theta_{\widehat\jmath}\) unconditionally with probability at least
\(1-\alpha\) under every allowed mechanism and cost law. This follows
from \(|X_i-\theta_i|\le|\epsilon_i|+\sqrt{v_+}|\zeta_i|\) and a union
bound across units and stages.
For a risk band
\(\Theta_K(H)=\{\theta:\max_i\theta_i-\min_i\theta_i\le H\}\), we define
\begin{equation}
\mathfrak M^o_{K,R}(H)=
\inf_{C\in\mathcal H^o_{K,R}}
\sup_{\theta\in\Theta_K(H),\,\eta\in\mathcal E,\,j}
\mathbb{E}_{\theta,\eta}\{\operatorname{Leb}C_{j,R}\mid E_j\},
\qquad o\in\{f,c\}.
\label{eq:natural-risk}
\end{equation}
We also consider the larger parameter--label domain, which we call the selected-shortfall domain,
\[
 \mathcal T_K(H)=\{(\theta,j):h_j(\theta)\le H\},\qquad
 h_j(\theta)=\max_i\theta_i-\theta_j.
\]
Write \(\widetilde{\mathfrak M}^{o}_{K,R}(H)\), \(o\in\{f,c\}\),
for the same minimax criterion with the risk supremum over \(\mathcal T_K(H)\) and
\(\eta\in\mathcal E\); this domain permits arbitrarily weak rivals
while keeping the selected label's disadvantage bounded. At an unknown fixed panel, honesty \eqref{eq:natural-honesty} is required for every \(\vartheta\in\mathbb R^K\), and the risks take the additional supremum over panels of span \(\max_i\vartheta_i-\min_i\vartheta_i\le S_\vartheta\), for a fixed \(S_\vartheta\ge0\). This is the unknown-panel criterion.

\paragraph*{Conventions}
\label{sec:natural-conventions}
The following conventions hold unless a result states otherwise.
Honesty is global over qualities, mechanism points and labels. Risk
domains restrict where risk is evaluated. The constructions take as
inputs the observed archives, known parameters and class bounds, without
access to the risk domain or evaluation actions. Lower bounds allow all
honest confidence sets, including randomized, non-equivariant and
disconnected sets. Constants such as \(C_{K,\alpha}\) may depend on
\(K\), \(\alpha\) and \(\mathcal E\) and are uniform in \(\theta\), \(H\) and \(R\). The uniform recovery bounds leave radius constants implicit.
We use \(f\asymp g\) for a ratio \(f/g\) bounded above and below by
positive constants, \(f\lesssim g\) and \(f\gtrsim g\) for the
one-sided comparisons, \(f\gg g\) for \(f/g\to\infty\), and \(O_P(1)\)
for boundedness in probability.

\subsection{What the full and coarse records permit}
The three-unit comparison separates the cost of learning the
response mechanism from the cost of deleting the interim level.

\begin{theorem}[Stage records and calibration with three units]
\label{thm:natural-coarse}
Under the registered forecast \(s=3\), Assumption~\ref{ass:natural-rectangle}
and the reference design in \eqref{eq:natural-calibration}, fix \(K=3\).
For \(0<\alpha<1\), put \(z_\alpha=\sqrt{\log(e/\alpha)}\) and
\(b_{\alpha,R}=\min\{1,z_\alpha/\sqrt{R+1}\}\).

\emph{(a) Gaussian benchmark.}
The minimax orders on both risk domains for every \(H,R\ge0\) are
\begin{equation}
\label{eq:natural-coarse-rate}
\begin{array}{l@{\quad}c@{\quad}c}
 & \text{Full }(Y,X) & \text{Coarse }(P_3Y,X)\\
\text{Unknown }(\beta,v)\text{, measured references}
    & z_\alpha+Hb_{\alpha,R} & z_\alpha+H\\
\text{Known }(\beta,v)=(1/2,3)
    & z_\alpha & z_\alpha+H .
\end{array}
\end{equation}
The same four orders hold for optimal risk at the common truth
\(\theta=H(-1,0,-1/10)\), \((\beta,v)=(1/2,3)\), \(j=1\), with the
honesty requirement of each row. The constants are uniform for
\(0<\alpha\le\alpha_0<1/2\) with fixed \(\alpha_0\).

\emph{(b) Dependent actions and joint stage errors.}
The four upper bounds in (a) hold uniformly over the class below, with
the same uniformity in \(\alpha\). The matching lower bounds hold at
the common quality and mechanism point in (a) for every admissible
pair of kernels and densities there. Evaluation and its independent
references share the forecast and \((\beta,v)\), and may differ in
their kernels and densities. Honesty ranges over the class, including
the action marginals specified by each candidate exponent. In
environment \(a\in\{\mathrm e,\mathrm r\}\), code high actions
as ones and let
\(\Pr(A=u\mid Y)=Q^a_{P_3Y}(u)\) for \(u\in\{0,1\}^3\). Each \(Q^a_y\)
has marginals \(p_i(y)=G_{i,3}(y)^\beta\). With \(w_u(y)\) the product
probability of \(u\) under these marginals, require
\(c_Aw_u(y)\le Q^a_y(u)\le C_Aw_u(y)\) for fixed known
\(0<c_A\le1\le C_A<\infty\). Given \(Y\), the action draw is
independent of the future errors \(\zeta\).
The joint standardized errors \((\epsilon,\zeta)\) are independent
across contests, with positive density \(f^a\) on \(\mathbb R^6\)
in environment \(a\). Each \(\epsilon_i\) has mean zero and variance
one. For each \(i\), \(\mathbb{E}(\zeta_i\mid\epsilon)=0\) and
\(\mathbb{E}(\zeta_i^2\mid\epsilon)=1\). With \(\phi_{I_6}\) the standard Gaussian
density on \(\mathbb R^6\), require \(g^a=\log(f^a/\phi_{I_6})\) to satisfy
\[
 |g^a(\xi)-g^a(\xi')|\le B+L_g\|\xi-\xi'\|,\qquad
 \xi,\xi'\in\mathbb R^6,
\]
for fixed known \(B,L_g\ge0\).
All four orders in each part continue to hold when the evaluation
action profile is observed, with coverage still conditional on the
winning label. In part~(b), the four orders also hold when both
joint error densities are known.
\end{theorem}

\begin{proof}
Appendix Sections~\ref{app:reference}--\ref{app:record-lower} prove
part~(a) at fixed confidence, including when evaluation actions
are observed. For the uniform-in-confidence and joint-error
bounds, the following outlines the full proof.
With the full record, a linear threshold selects between the two
centers below and gives radius \(O(z_\alpha)\). The Gaussian and
joint-error proofs are in Supplement Sections~\supnum{supp:nat-one-center}
and~\supnum{supp:nat-coarse-lower}, respectively. The reference rectangle has mean diameter \(O(b_{\alpha,R})\)
(Supplement Section~\supnum{supp:nat-experiment}).
The coarse interval uses
\(X_j\pm C\{z_\alpha+\|P_3(X-2Y)\|\}\).

For the calibration lower bound, the exponent path fixes the
dominant score configuration and moves the target by order \(H|t|\).
A bound of order \(Rt^2\) on the reference Kullback--Leibler (KL)
divergence permits alternatives with
\(|t|\lesssim b_{\alpha,R}\). The coarse path translates all interim
scores at the dominant configuration by the same amount, which the
coarse record loses, and leaves references unchanged. Integrating
the inclusion probabilities along the two paths gives the two costs.
A common quality shift gives the \(z_\alpha\) term at every truth.
The comparisons keep the error densities fixed (Supplement
Section~\supnum{supp:nat-coarse-lower}).
\end{proof}

Requiring coverage conditional on both the winner label and the
observed action profile forces infinite risk in the Gaussian model.
It suffices to consider the all-low profile. Each gain is bounded by
the total variation (TV) distance between the two forecast normals with
variances \(1\) and \(s\), so independence or the profile bounds in
part~(b) give a uniform lower bound \(q_0>0\) on the all-low
propensity. The selected law given the all-low profile has density ratio in
\([q_0,q_0^{-1}]\) relative to the homogeneous Gaussian winner law.
Coverage \(1-\alpha\) under the all-low law gives at least
\(q_0(1-\alpha)>0\) coverage under the homogeneous law. The infinite
expected measure from Proposition~\ref{prop:classical-obstruction}(iii)
then transfers back to the all-low law and hence to the winner-conditioned
mixture, which gives that profile positive mass.

In the Gaussian model with forecast \(s=3\) and
Assumption~\ref{ass:natural-rectangle}, for each fixed \(K\ge3\) the
coarse record alone gives an honest interval with conditional expected
length at most \(C_{K,\alpha}(1+h_j)\) (Supplement
Section~\supnum{supp:nat-coarse-lower}).

With measured references and an unknown mechanism, for
\(0<\alpha\le\alpha_0\) the ratio of full to coarse risk in
\eqref{eq:natural-coarse-rate} tends to zero exactly when \(H/z_\alpha\)
and \((R+1)/z_\alpha^2\) both diverge. When \(H\gg z_\alpha\), matching
the known-mechanism order at that coverage level requires
\(R+1\gtrsim H^2\).

The log-increment condition in part~(b) preserves the leading Gaussian
quadratic tail rate. At the three-unit benchmark, a sequence of smooth
unit-variance future error laws obeys the Gaussian sub-Gaussian bound
and approaches the Gaussian law in total variation and in both KL
directions. Each log density ratio to Gaussian has a negative leading quadratic term in the tails, so the log-increment condition fails. For each law in the sequence, every honest
set has infinite conditional expected measure at every truth, even
with full stage records, observed actions and a known error law.
Requiring coverage under both the Gaussian law and any one of these
alternatives makes the same risk infinite at every Gaussian mean vector,
even with any fixed finite number of independent reference contests
(Supplement Section~\supnum{supp:nat-coarse-lower}).

\paragraph*{Unknown stage shares}
The known split of the mean between stages matters for recovery.
For three units with independent Gaussian stage errors,
actions independent given \(Y\), and \((\beta,s,v)=(1/2,3,3)\),
split each contest's qualities in proportions \(\lambda\) and
\(1-\lambda\), using the same share in both environments. Require honesty for
\(\lambda\) in a sufficiently small fixed neighborhood of \(1/2\).
At true \(\lambda=1/2\) and fixed confidence, the worst risk on either
domain is of order \(1+H\) for either archive when the common quality
level is unrestricted. A finite reference design using full records
and adapting only to its own history cannot reduce that order
(Supplement Section~\supnum{supp:nat-coarse-lower}).

\subsection{Recovery and calibration of the individual target}
At fixed confidence, the Gaussian full-record orders in
Theorem~\ref{thm:natural-coarse}(a) extend to every fixed \(K\ge3\).

\begin{theorem}[Full records in the simultaneous experiment]
Fix \(K\ge3\) and \(0<\alpha<1\).\label{thm:natural-full} Under
\eqref{eq:natural-scores}--\eqref{eq:natural-calibration}
and Assumption~\ref{ass:natural-rectangle},
\begin{equation}
\mathfrak M^f_{K,R}(H)\asymp
\widetilde{\mathfrak M}^{f}_{K,R}(H)\asymp
1+\frac{H}{\sqrt{R+1}}\qquad(H\ge0,\ R\ge0).
\label{eq:natural-full-rate}
\end{equation}
One globally honest connected interval \(C^{f,*}_{j,R}\) (defined in \eqref{eq:natural-set}), using neither \(H\) nor \(h_j\), satisfies the pointwise upper bound
\begin{equation}
 \mathbb{E}_{\theta,\eta}\{\operatorname{Leb}C^{f,*}_{j,R}\mid E_j\}
 \le C_{K,\alpha}\left\{1+\frac{h_j(\theta)}{\sqrt{R+1}}\right\}.
 \label{eq:natural-selected-gap-risk}
\end{equation}
It attains both minimax bounds simultaneously for all \(H,R\).
With \(\eta=(\beta,v)\) known, the interval has a fixed radius.
\end{theorem}

\paragraph*{Construction of the full-record interval}
\label{sec:natural-mechanism}
Put \(S_Y=\sum_iY_i\),
\(S_X=\sum_iX_i\), and
\begin{equation}
P_i(y)=\min_t\left\{\frac{(t-y_i)^2}{6}
              +\frac12\sum_{k\ne i}(y_k-t)_+^2\right\}.
\label{eq:natural-energy}
\end{equation}
The forecast win probability \(\Psi_3(i;y)\) has exponential order
\(e^{-P_i(y)}\). Sort the rival scores to find the minimizing
crossing \(c_i(Y)\). The derivative for unit \(j\) is
\(q_j(Y)=\partial_jP_j(Y)=\{Y_j-c_j(Y)\}/3\). Define
\begin{align}
Q^*_{\eta,j}&=
\frac{2\{(v+1)Y_j-X_j+v\beta q_j(Y)\}}{v-1},
\label{eq:natural-native-center}\\
L_j(v)&=2Z_j+\frac{2(S_X-2S_Y)}{v-1}.
\label{eq:natural-low-center}
\end{align}
The interim-score-dependent probability of a high action shifts the
ordinary Gaussian stage contrast among winners, and the correction
\(2v\beta q_j(Y)/(v-1)\) removes that shift under the leading
\(\exp(-\beta P_j)\) tilt by Gaussian integration by parts
\citep{Stein1981_Mean}.
The proof controls the remaining response factors on the
dominant selected configurations and bounds the error of \(L_j(v)\) on profiles with \(A_j=L\) (Supplement
Lemma~\supnum{lem:policy-native}). The centers share an observable Lipschitz bound in \(\eta\) with conditional mean \(O(1+h_j)\) given \(E_j\) (Supplement
(\supnum{eq:policy-native-envelope-moment}) and
(\supnum{eq:nat-selected-gap-moment})).
At fixed \(X\), a common shift of \(Y\) preserves the gains and
\(q_j(Y)\) but changes both centers and the branch statistic \(S_X-2S_Y\), so the coarse archive determines neither center.

Set \(S=S_X-2S_Y\) and \(d_j=\max_iY_i-Y_j\). Define
\[
 m_{\eta,j}(Y,X)=
 \begin{cases}
 L_j(v),&S<-\sqrt{1+d_j},\\
 Q^*_{\eta,j},&S\ge-\sqrt{1+d_j}.
 \end{cases}
\]
The square-root threshold suffices at fixed confidence. For the bound
uniform in \(\alpha\) in Theorem~\ref{thm:natural-coarse}, use the same
centers and select \(L_j(v)\) when \(S<-\tau_{\rm g}(1+d_j)\), where
\(\tau_{\rm g}>0\) is fixed by the mechanism rectangle. Both thresholds use only the observed scores. The linear threshold gives a Gaussian bound
on the probability of selecting the wrong center at a large true
deficit (Supplement Section~\supnum{supp:nat-one-center}).
For known \(\eta\), uniform tightness of the selected center's error
gives a fixed radius \(A^{\rm one}_{K,\alpha}\) (Supplement
Proposition~\supnum{prop:nat-one-center}).

Under Gaussian stage errors and conditionally independent actions,
for \(R\ge1\) the reference rectangle \(\widehat{\mathcal E}_R\)
inverts a \citet{Hoeffding1963_Bounded} bound for the action counts
and a \(\chi^2\) pivot for the high-action squares. It has coverage at
least \(1-\alpha/2\) and mean diameter \(O((R+1)^{-1/2})\) (Supplement
Section~\supnum{supp:nat-experiment}). The confidence set is
\begin{equation}
C^{f,*}_{j,R}=
\left[\inf_{\eta\in\widehat{\mathcal E}_R}m_{\eta,j}-A^{\rm one}_{K,\alpha/2},
      \sup_{\eta\in\widehat{\mathcal E}_R}m_{\eta,j}+A^{\rm one}_{K,\alpha/2}\right].
\label{eq:natural-set}
\end{equation}
The range uses the four \(Q^*\) corners or the two \(L_j\) endpoints.
For \(R=0\) use \(\widehat{\mathcal E}_0=\mathcal E\).

At fixed \(K\) and winner shortfall, the pointwise upper bound
\eqref{eq:natural-selected-gap-risk} allows arbitrarily weak rivals.
For label 1 at \(\theta=(-h,0,-x,\ldots,-x)\), it stays bounded
as \(x\to\infty\) with \(h\) fixed. With Gaussian shocks
and fixed \(K>3\), appending rivals of quality \(-100h\) to the three-unit
truth in Theorem~\ref{thm:natural-coarse} preserves the full-record lower
order \(1+h/\sqrt{R+1}\) at true \(\eta=(1/2,3)\) under rectangle-wide
honesty for all \(h,R\ge0\). Taking \(h\) as a small fixed multiple of
\(H\) puts the paths in either risk domain, and common shifts preserve both. The minimax orders therefore hold with honesty required only on the chosen risk domain. The same interval attains both orders without \(H\)
\citep[cf.][]{CaiLow2004_Adaptation}. The lower bounds are proved in
Supplement Sections~\supnum{supp:nat-beta-lower}
and~\supnum{supp:nat-coarse-lower}.

For three units and a fixed, known \(s>1\), the next theorem gives the
cutoff \(v_c\) and matching risk orders, including at \(v=v_c\).

\begin{theorem}[Three-unit variance threshold]
\label{thm:natural-threshold}
Let \(K=3\), with power-law costs of exponent \(\beta>0\) and actual
high-action variance \(v>1\). Use the same known forecast variance
\(s>1\) in evaluation and references, with gain \(G_{i,s}(Y)\).
Let \(v_c=v_c(\beta,s)>1\) solve
\((v_c+1)(2v_c-3)=3\beta v_c/(1+2s)\),
and set \(\Delta_v=(v-v_c)_+\), with \(1/0=\infty\).

Require winner-label coverage at all qualities and for every kernel
and density permitted by each part. If the mechanism is unknown, require coverage at every \((\beta,v)\) in a
compact rectangle in \((0,\infty)\times(1,\infty)\) with a nondegenerate
variance side. At a known mechanism, coverage uses that mechanism
alone. Evaluate risk at a fixed true \((\beta,v)\), taking
the supremum over qualities and labels on either risk domain.

\emph{(a) Risk at each fixed independent error law.}
Apply the action bounds of Theorem~\ref{thm:natural-coarse}(b)
with marginals \(G_{i,s}^{\beta}\), and draw actions independently
of future errors given \(Y\). Standardized errors are independent
across stages and units. Each stage uses a common density of
mean zero and variance one with \(m\phi\le f\le M_\phi\phi\) for
fixed known \(0<m\le1\le M_\phi<\infty\). Evaluation and references
have the same action kernel and pair of stage densities. The
orders below hold for each fixed choice of this common kernel
and density pair, with coverage still over the entire independent
class. The variance alternatives used for the lower bound may change
the density shape.

\emph{(b) Worst-case risk over joint laws.}
Use the action draw and joint error classes of
Theorem~\ref{thm:natural-coarse}(b), with marginal high-action
probabilities \(G_{i,s}^{\beta}\). The two environments share
\(s,\beta,v\). The risk supremum ranges over the action kernels and
joint densities in both environments, which may differ.

For both parts, with an unknown mechanism and \(R\) measured references
at a known-zero panel, the full-record minimax order is
\(1+\min\{H,\Delta_v^{-1}+H/\sqrt{R+1}\}\).
With only action logs and an unknown mechanism it is \(1+H\).
With a known mechanism it is \(1+\min\{H,\Delta_v^{-1}\}\).
The coarse-record minimax order is \(1+H\) in all three cases.
For fixed \(0<\alpha<1\), constants are uniform on the mechanism
rectangle, or on compact parameter sets when the mechanism is known,
and for \(s\) on compact subsets of \((1,\infty)\).

In (a) and (b) with an unknown mechanism, one connected interval
using measured references obeys
the upper bound with \(H\) replaced by \(h_j\) at each truth, using
neither \(H\) nor the evaluation actions.
In part~(b) the measured-reference lower bound of order \(1+H/\sqrt{R+1}\), the
logs-only order and the coarse order hold at each fixed kernel and
density pair.
The lower bounds allow independent randomization and apply even if
evaluation actions are observed.
\end{theorem}

At fixed \(\Delta_v>0\), the quadratic energy gap between the all-high
profile and the lowest-energy competing profile makes small interim
gaps exponentially rare conditional on winning as the quality
shortfall grows. Using the coarse interval
for small gaps contributes \(O(1+\Delta_v^{-1})\) to conditional
expected length. At \(v_c\), the all-high profile and a competing
mixed profile have equal quadratic energies along the symmetric path
\(h(-2,1,1)\), so lower-order tail terms govern their probability ratio
conditional on winning. The Gaussian lower bound tilts the all-high
winner-conditioned law along this path (Supplement
Section~\supnum{supp:weak-variance}).

Equal shortfall and span can give different pointwise risks. With a
known Gaussian mechanism at the cutoff, the first unit has full-record
risk of order \(1+H\) at \((0,H,H)\) and bounded risk at
\((0,H,(1-\delta)H)\) for small fixed \(\delta>0\). This comparison
persists on a \(\delta\)-dependent range of high-action variances below the cutoff. With
measured references and an unknown mechanism, the second order becomes
\(1+H/\sqrt{R+1}\). The coarse risk has order \(1+H\) at both truths.

At the cutoff in part~(b), the two densities can vary separately in
the coverage requirement. Let \(L_*\) be the critical log-increment
slope, an explicit function of \((\beta,s)\) (Supplement
Section~\supnum{supp:critical-fixed-law}). With a known mechanism,
every fixed law has risk of order \(1+H\) if \(L_g<L_*\), and a
fixed smooth law gives bounded risk if \(L_g>L_*\). The Gaussian law
gives the worst-case order in both regimes.

\paragraph*{Signed and squared references at the cutoff}
With a known cutoff mechanism, \(0<\beta<1\) and \(L_g\ge L_*\), one
smooth shared density \(f_*\) gives bounded full-record risk when \(f_*\) is known. Under honesty over the shared-density class,
paired interim scores and signed standardized residuals recover that
order precisely when \(\log(e+R)\gtrsim H^{2+2\beta/(3+2\beta)}\).
Keeping all interim scores, actions and individual second-stage squares
leaves risk of order \(1+H^\beta\) for every \(R\) at the same law.
The comparison holds at each fixed pair of true action kernels and
allows observed evaluation actions. Supplement
Section~\supnum{supp:critical-fixed-law} gives the exact rates and
attaining intervals.

\paragraph*{Rounded evaluation scores}
In the Gaussian model at or below the cutoff, every honest set based on
fixed-grid scores has infinite conditional expected measure, even at
equal qualities with the winner label retained. With bounded rounding error,
recording the dyadic scale of the sum of both winning margins before
rounding restores order \(1+H\) (Supplement
Section~\supnum{supp:weak-variance}).
In the three-unit Gaussian benchmark of
Theorem~\ref{thm:natural-coarse}, keeping the winner label and storing
scores to within \(\varepsilon_{\rm sc}\) permits a single-center radius of
\(C_K(z_\alpha+\varepsilon_{\rm sc})\) in the construction of Supplement
Proposition~\supnum{prop:nat-one-center}. Supplement
Section~\supnum{supp:nat-coarse-lower} also treats interim ranks.

The next two corollaries compare reference records and panels.

\begin{corollary}[Known parameters, logs only and unknown panels]
In the setting of Theorem~\ref{thm:natural-full}:\label{cor:natural-full-variants}
\begin{enumerate}
\item[(i)] The order in \eqref{eq:natural-full-rate} holds when
\(v=3\) is known, using only the action logs, and when \(\beta=1/2\)
is known and \(v\) must be learned from measured references.
On \(\mathcal E_0\), either known parameter can take any value
in its stated interval, including the endpoints.
\item[(ii)] If \(v\) is unknown and only action logs are retained,
both full-record minimax risks have order \(1+H\) for every \(R\).
\item[(iii)] Under the unknown-panel criterion, the preceding orders
and Theorem~\ref{thm:natural-full} continue to hold, with \((\nu,S_H')\)
replacing \((N_H,S_H)\) in the measured-reference cases. Constants
may depend on \(S_\vartheta\), which the procedures do not take as input.
\end{enumerate}
In the references, one prespecified label's gains and actions,
together with its measured summaries when needed, suffice for
Theorem~\ref{thm:natural-full}, parts~(i)--(iii) of this corollary
and the measured-reference rates in Theorems~\ref{thm:natural-coarse}
and~\ref{thm:natural-threshold}(a)--(b), with gains computed at the
known forecast. With known \(\beta\), the count and square summary
suffice for variance calibration. In Theorem~\ref{thm:natural-coarse},
one label's logs suffice when \(v=3\) is known.
\end{corollary}

In the Gaussian zero-panel setting of Theorem~\ref{thm:natural-full},
if high-action scores are measured only in a prespecified reference
subset, its size replaces \(R\) in the unknown-\(v\) order even with all
action logs. Table~\ref{tab:resource-map} summarizes the designs with those logs.

\begin{table}[htbp]
 \caption{Full evaluation records on either risk domain with independent
 known-zero references and \(N=R+1\). Logs retain interim contrasts and
 actions. The first three rows use the Gaussian model at fixed \(K\) and
 \(s=3\). The fourth evaluates the unknown-mechanism risk at a fixed
 true \((\beta,v)\), for each fixed common kernel and pair of independent
 stage densities in part~(a) of the cited theorem and in the worst
 case over joint laws in part~(b).}
\label{tab:resource-map}
\centering\small
\begin{tabular}{@{}p{.51\linewidth}p{.46\linewidth}@{}}
\toprule
Reference information & Conditional risk order\\
\midrule
Action logs with \(v\) unknown &
  \(1+H\) (Corollary~\ref{cor:natural-full-variants})\\
Action logs, \(\eta\in\mathcal E_0\) and \(v\) known &
  \(1+H/\sqrt N\) (Corollary~\ref{cor:natural-full-variants})\\
Logs and pooled high-action squares, fixed \(K\), \(s=3\) &
  \(1+H/\sqrt N\) (Theorem~\ref{thm:natural-full})\\
Same fields, \(K=3\), known forecast \(s>1\) &
  \(1+\min\{H,\Delta_v^{-1}+H/\sqrt N\}\) (Theorem~\ref{thm:natural-threshold}) \\
\bottomrule
\end{tabular}
\end{table}

To omit action logs, each of \(M\) independent references
records one prespecified label and its second-stage score regardless
of action or final rank. A prespecified subset of \(L\le M\) references
also records that label's gain from \eqref{eq:natural-gain}. Let \(b\)
be the smallest count across the \(K\) labels in the other \(M-L\)
references.

\begin{corollary}[Logging public gains with reference scores]
\label{cor:natural-score-reference}
In the fixed-$K$ experiment of Theorem~\ref{thm:natural-full}, use full
evaluation records and the score-and-gain archive to learn $(\beta,v)$.
If the panel is known to have equal qualities, the minimax order on
either domain is $1+H/\sqrt{M+1}$ even with the common quality unknown.
Under the unknown-panel criterion it is $1+H/\sqrt{1+L+b}$ on either
domain, with the lower bound already at the zero panel. The upper
bounds use connected intervals without \(H\) or \(S_\vartheta\) as
inputs. The constants may depend on the bound \(S_\vartheta\).
\end{corollary}

The score mixture identifies \(v\) and the high-action weight.
Known equal qualities fix the gain law, and a recorded gain \(g\)
gives mixing weight \(g^\beta\) at any panel. The zero-panel lower bound
in the unknown-panel case uses honesty over all panels. Balancing the
score-only labels gives \(b=\lfloor(M-L)/K\rfloor\) (Supplement
Sections~\supnum{supp:nat-experiment} and~\supnum{supp:nat-beta-lower}).

\paragraph*{Reusing reference contests when mechanisms may differ}
One reference archive may serve many evaluations, motivating coverage
conditional on each realized archive in a high-probability set. Use the Gaussian
power model with \(s=3\), full evaluation records and an archive of
\(R\) independent measured reference contests at a
known-zero panel, independent of evaluation. The mechanisms
\(\eta_r,\eta_e\in\mathcal E\) satisfy
\(\eta_e-\eta_r\in D\) for known compact \(D\ni0\) of radius
\(d=\max_{a\in D}\|a\|_2\). For
\(0\le\delta\le1\), require winner-label coverage averaged over
reference draws and, for each \(\eta_r\), a set of reference archives of probability
at least \(1-\delta\) giving coverage at least \(1-\alpha\) conditional on each
archive and \(E_j\) for every compatible \(\eta_e\), quality vector and
label. For any single evaluation using the archive, the same good set
suffices.
At each compatible mechanism pair, risk is the expected Lebesgue measure, averaging over reference draws
and conditioning on \(E_j\) in the evaluation. The risk
supremum also ranges over the compatible mechanism pairs. Put
\(a_{R,\delta}=1\wedge\sqrt{\log(e/\delta)/(R+1)}\) for \(0<\delta\le1\)
and \(a_{R,0}=1\).

\begin{proposition}[Reference reuse and mechanism drift]
\label{prop:natural-calibration-drift}
Fix \(K\ge3\), \(0<\alpha<1\) and \(\mathcal E\) satisfying
Assumption~\ref{ass:natural-rectangle}. There is \(d_0>0\) such that,
uniformly over compact connected \(D\) with \(d\le d_0\), the full-record minimax order
on either risk domain is
\begin{equation}
 1+H(a_{R,\delta}+d).
 \label{eq:natural-calibration-drift}
\end{equation}
For each specified \(\delta\), one interval attains this order for all
\(H,R\). On the common good set of reference archives, its expected
length conditional on the archive and \(E_j\) is at most
\(C\{1+h_j(a_{R,\delta}+d)\}\), uniformly over compatible evaluation
truths. The lower bound holds at a fixed matched interior mechanism, over
qualities and labels. The matched mechanism can be \((1/2,3)\)
whenever this point is interior, as in \(\mathcal E_0\).
\end{proposition}

Enlarging the reference region by \(D\) accounts for the local
misspecification \citep{BonhommeWeidner2022_Sensitivity}. For
\(\delta>0\), bounded risk at large \(H\) is
equivalent to \(R+1\gtrsim H^2\log(e/\delta)\) and \(Hd=O(1)\).
At \(\delta=0\), the risk is of order \(1+H\).
For a fixed finite list of small offsets containing zero, a union of intervals has
optimal expected measure of order \(1+Ha_{R,\delta}\). A single interval
adds \(Hd\) for \(\alpha<1/2\) (Supplement Section~\supnum{supp:nat-directional-calibration}).

\subsection{Stage records with more units}
\label{sec:natural-many-units}
Theorem~\ref{thm:natural-full} permits constants that depend on \(K\).
We now compare full and coarse risks as \(K\) grows in the
Gaussian power model with \(s=3\) on \(\mathcal E_0\). Put
\(b_K=\sqrt{\log(eK)}\), let \(\mu_K(\beta)\) be the expected number of
high actions in one zero-panel reference contest, and write
\(\widetilde{\mathfrak M}^{f}_{K,R}(H;\beta)\) for the full-record minimax
risk over \(\mathcal T_K(H)\) and \(v\in[2.9,3.1]\) at the exponent
\(\beta\), among confidence sets honest over all of \(\mathcal E_0\).

\begin{theorem}[Full records with many units]
\label{thm:natural-dimension}
Uniformly in \(K\ge3\), \(R\ge0\), \(H\ge0\) and \(\beta\in[.3,.7]\),
\begin{equation}
 \widetilde{\mathfrak M}^{f}_{K,R}(H;\beta)\asymp
 b_K+\frac{H}{\sqrt{1+R\mu_K(\beta)}},
 \label{eq:natural-dimension-rate}
\end{equation}
with constants depending only on \(\alpha\). One connected interval
attains the upper bound without knowing either parameter. The order
also holds at each fixed true \(v\) under the same rectangle-wide
honesty requirement. The lower bound allows known \(\beta\). With both
parameters known the risk on \(\mathcal T_K(H)\) is of order \(b_K\) for every \(H\).
\end{theorem}

\begin{theorem}[Coarse records with many units]
\label{thm:natural-coarse-many}
Use the Gaussian power model with \(s=3\) on \(\mathcal E_0\) and
the measured known-zero references in \eqref{eq:natural-calibration}.
A coarse set of at most two intervals, using neither \(H\) nor
the mechanism, has risk at most
\(C_\alpha[b_K+H\{K^{-2}+(1+R\mu_K(\beta))^{-1/2}\}]\) on either risk
domain, uniformly in \(K\ge3\) and \((\beta,v)\in\mathcal E_0\).
At \(\eta_0=(.3,2.9)\), for all \(K\ge K_0=1903\), the coarse
minimax risk over \(\mathcal T_K(H)\) at
$\eta_0$, among confidence sets honest over $\mathcal E_0$, satisfies
\begin{equation}
 \widetilde{\mathfrak M}^c_{K,R}(H;\eta_0)\asymp
 b_K+H\Bigl\{K^{-2}+\frac1{\sqrt{1+R\mu_K(.3)}}\Bigr\},
 \qquad H,R\ge0,
 \label{eq:natural-coarse-dimension}
\end{equation}
with constants depending only on $\alpha$. With the same mechanism
$\eta_0$ known, the calibration term is absent. Both orders hold
over the same selected-shortfall domain when the evaluation record
also includes the action profile.
\end{theorem}

At \(\eta_0\) in \eqref{eq:natural-coarse-dimension}, recording and
calibration costs balance when \(R\mu_K(.3)\asymp K^4\). The recording
term alone dominates \(b_K\) when \(H\gg K^2b_K\). The upper bound
plugs two level estimates into the full-record center (Supplement
(\supnum{eq:nat-coarse-far-upper})--(\supnum{eq:nat-coarse-joint})).
Exact endpoint checks give the sufficient onset \(K_0\)
\citep{QuEtAl2026_StageRecordsCode}. Supplement
(\supnum{eq:nat-coarse-uniform-far-lower}) gives the analytic finite-\(H\)
lower bound.

The worst-case risk over \(h_j=0\) is already of order \(b_K\), even
with a known mechanism and observed evaluation actions. At a known mechanism, the corrected
center \(Q^*_{\eta,j}\) attains it using only the stage scores
(Supplement (\supnum{eq:nat-growing-best-risk}) and
Proposition~\supnum{prop:nat-growing-radius}).
The per-contest count \(\mu_K(\beta)\) grows polynomially in \(K\).
Small-gain actions carry exponent information of order
\(\mu_K(\beta)\log^2(eK)\), while measured scores carry variance
information of order \(\mu_K(\beta)\). With \(v\) known, count-based
calibration from logs alone gives order
\(b_K+H/\{1+R\mu_K(\beta)\log^2(eK)\}^{1/2}\)
(Supplement (\supnum{eq:nat-growing-dose-beta}) and
Corollary~\supnum{cor:nat-exponent-information}).

A winner with zero shortfall can have a large quality lead, which the band \(\Theta_K(H)\) bounds by \(H\). For all
sufficiently large \(K\), the minimax risk over the full rectangle
is of constant order on the band of diameter \(H\le c_0b_K\) for either
archive. The attaining sets need no references. On the diameter band
the order in \eqref{eq:natural-dimension-rate} holds at each \(\beta\)
for \(H\ge C_0b_K\) (Supplement
(\supnum{eq:nat-narrow-diameter}) and
Corollary~\supnum{cor:nat-growing-calibration}).

At the same known Gaussian mechanism \((\beta,s,v)=(.3,3,2.9)\)
and on the selected-shortfall domain, the effect of deleting the
common level varies with the number of units. The coarse risk has
order \(1+H\) for \(K=3\) (Theorem~\ref{thm:natural-threshold}).
For \(K=5\), a finite union of intervals attains bounded conditional
expected measure (Remark~\ref{rem:five-units}). For \(K\ge K_0\), the
risk has order \(b_K+HK^{-2}\) (Theorem~\ref{thm:natural-coarse-many}).
A weak additional rival can anchor the missing level in the
three-unit lower-bound construction (Supplement
Section~\supnum{supp:nat-coarse-lower}).
The coarse order at \(K=4\) remains open as a function of the mechanism.
For \(6\le K<K_0\) at \(\eta_0\), the selected-shortfall bounds are of
order \(b_K\) for the lower bound and \(b_K+H/K^2\) for the upper bound.

\begin{remark}[Five units]
\label{rem:five-units}
For known $\beta\in[.3,.7]$ and known $s,v$ independently in
$[2.9,3.1]$, a globally honest coarse finite union of uniformly
bounded total measure exists for the power rule and the stable cost
class of Section~\ref{sec:natural-robustness}. Its conditional
expected span is at most $C(1+h_j)$. The coarse record locates the
missing level up to a finite list. With an independent reference region
for \((\beta,s,v)\) of joint coverage at least \(1-\alpha/2\) and
mean coordinate widths \(w_\beta,w_s,w_v\), the construction gives
conditional expected measure at most
\(C_\alpha\{1+h_j(w_\beta+w_s+w_v)\}\).
 Supplement Section~\supnum{supp:five-derivations} proves the bound.
 The energy sign comparison uses an exact rational certificate. The other
 results do not use this remark.
\end{remark}

\subsection{Cost shape, recovery and calibration}
\label{sec:natural-robustness}
We keep the fixed-\(K\) Gaussian model with \(s=3\), full evaluation
records and both risk domains of Theorem~\ref{thm:natural-full}. When
\((\beta,v)\) is known, stability of the cost-tail envelope characterizes
bounded risk uniformly over the mechanism rectangle, costs and qualities. With unknown parameters,
the calibration rate can be an inverse power of \(\log(e+R)\).

With $g_*=\operatorname{TV}\{N(0,3),N(0,1)\}$ and $s_*=-\log g_*$, let the
cost CDF satisfy $F(0)=0$,
$p_*\le F(g_*)\le1-\rho$, with fixed $0<p_*\le1-\rho<1$. For
\(\zeta_\beta(x)=-\log F(e^{-x})-\beta x\), assume
\[
 |\zeta_\beta(t)-\zeta_\beta(x)|
 \le B+\int_x^t\omega(u)\,du,\qquad s_*\le x\le t,
\]
where $B\ge0$ and $\omega\ge0$ are known and $\omega$ is locally
bounded, nonincreasing and tends to zero.
For $B=0$ these are the costs $F(c)=c^\beta\ell(c)$, $c\le g_*$, with
$\ell(c)=\ell(g_*)\exp\{\int_c^{g_*}\kappa(x)\,dx/x\}$ and
$|\kappa(x)|\le\omega(\log(1/x))$: the factor $\ell$ is slowly
varying at zero, in Karamata's representation
\citep[Section~1.3]{BinghamGoldieTeugels1987_RegularVariation} with a
known bound on the signed drift, whereas a positive $B$ adds atoms
and bounded roughness that may not settle. In both cases $\beta$ is
the actual log-tail index, \(-\log F(e^{-x})/x\to\beta\). Because gains are functions of the logged contrasts, reference actions are current status observations of the costs \citep{GroeneboomWellner1992_InformationBounds,GroeneboomMaathuisWellner2008_CurrentStatus}.

Put $N=R+1$, $\Omega(x)=\omega(s_*+x)$,
$W(t)=\int_0^t\Omega(x)\,dx$ and
\[
 A_B(t)=\begin{cases}
 \Omega(t),&B=0,\\
 \displaystyle\inf_{0\le u<t}\frac{B+W(t)-W(u)}{t-u},&B>0.
 \end{cases}
\]
For a fixed sufficiently large constant $t_0>0$, define $z_N(t)>0$ and $\rho_R$ by
\begin{gather*}
 z_N(t)e^{tz_N(t)/2}
   =N^{-1/2}e^{\{(1+\beta_+)t+W(t)\}/2},\\
 \rho_R=1\wedge\inf_{t\ge t_0}\{A_B(t)+z_N(t)\}.
\end{gather*}
This reference rate depends on the class endpoint \(\beta_+\), \(B\),
\(\omega\) and \(N\). The choice of \(t_0\) affects only constants.

We call the envelope stable when $L_\omega=\sup_{s\ge s_*}\sqrt{1+s}\,\omega(s)<\infty$.

\begin{proposition}[Recovery and calibration under cost-tail drift]
\label{prop:natural-cost-shape}
\emph{(a) Known exponent and actual variance.}
With \(F\) unknown, bounded full-record recovery
uniformly over this cost class, all qualities and
$(\beta,v)\in\mathcal E$ holds if and only if the envelope is stable.
Under honesty over the cost class, failure of stability forces
unbounded risk as qualities vary at \((\beta,v)=(1/2,3)\), even at
a fixed anchored-power cost law shared by evaluation and any
fixed finite reference sample.

\emph{(b) Unknown exponent and actual variance.}
Evaluation and reference share \((\beta,v)\), and their cost CDFs may
differ within the same stable class. With a known-zero reference panel,
the action logs and pooled high-action squares in
\eqref{eq:natural-calibration} yield a connected honest interval with
conditional expected length at most $C(1+h_j\rho_R)$ at each truth. On nondegenerate
exponent intervals within \([.3,.7]\) containing \(1/2\), the
full-record minimax order is \(1+H\rho_R\) on either risk domain.
The lower bound holds with one shared CDF and the complete measured
reference archive.
\end{proposition}

Supplement Proposition~\supnum{prop:nat-log-tail-stability} proves
both parts, with refinements for known parameters and fixed costs.
The center uses no estimate of \(F\). Part (b) covers every stable
envelope, including nonintegrable envelopes and envelopes without a
doubling property. For a large interim deficit \(d\), \(-\log G\asymp d^2\)
and $|\partial\log G|=O(1+d)$, giving the square-root stability scale.
When the reference cost law is known to belong to the power family,
calibration precision is \(N^{-1/2}\). For a stable envelope with
fixed \(B>0\) and an unknown reference CDF in the class specified by that envelope,
\[
 \rho_R\asymp1\wedge A_B(t_0+\log N/(1+\beta_+)).
\]
The constants are not uniform as $B\downarrow0$.

\paragraph*{Honesty at a fixed cost truth}
For a stable envelope with \(B>0\), suppose both experiments use a fixed cost law \(F_0\)
with index \(\beta_0\) satisfying the interior conditions of
Supplement Proposition~\supnum{prop:nat-log-tail-stability}.
At \(F_0\), take the risk supremum over admissible \(v\) and over
qualities and labels on either risk domain. Under honesty over the
whole cost class, the optimal risk has order
\[
 1+H\left\{1\wedge A_B\!\left(t_0+\frac{\log N}{1+\beta_0}\right)\right\}.
\] One interval adapts to the exponent, and the
lower bound holds at \(v=3\). The conditions admit atoms and some Gamma
and Weibull laws. Supplement Section~\supnum{supp:nat-log-tail} treats
unknown envelopes. Table~\ref{tab:natural-cost-resources} gives the
reference requirements for three known envelopes.
\begin{table}[H]
\caption{Calibration with an unknown cost distribution in the stable
class, with identical evaluation and reference CDFs and the exponent
interval of Proposition~\ref{prop:natural-cost-shape}(b). Here
$L_N=1+\log N$; constants depend on the fixed quantities of the class.}
\label{tab:natural-cost-resources}
\centering
\begin{tabular}{@{}lll@{}}
\toprule
Tail information & $\rho_R$ & Bounded-risk requirement\\
\midrule
$B=0$, $\Omega(t)=M(1+t)^{-a}$, fixed $M>0$, $a\ge1/2$ & $L_N^{-a}$
 & $L_N\gtrsim H^{1/a}$\\
$B>0$, $\Omega=0$ & $L_N^{-1}$ & $L_N\gtrsim H$\\
$B=0$, $\Omega=0$ & $N^{-1/2}$ & $N\gtrsim H^2$\\
\bottomrule
\end{tabular}
\end{table}

Tail bias--noise balances and adaptive estimation are established
\citep{CarpentierKim2015_Tail,BoucheronThomas2015_Tail,LedererSabourinTaheri_Tail};
honest adaptation in Pareto models uses testing and separated classes
\citep[Theorem~3.3]{CarpentierKim2014_TailIntervals}, and
a cost of honesty at a fixed Pareto law is already known
\citep{SasakiWang2024_Tail}. We add the modulus of continuity of the
reference experiment over rough cost distributions with \(F(g_*)\)
bounded away from zero and one, coupled to the complete
winner-conditioned laws and the individual target, with the same CDF in both experiments (Supplement Lemma~\supnum{lem:nat-small-shape-selected}).

\subsection{When the forecast rule is uncertain}
\label{sec:policy-learning}
The recovery results for the forecast-gain model so far use a known
\(s\). Fix \(K\ge3\) and keep the full evaluation record. The high-action
probability is \(F(G_{i,s}(y))\). The unknown forecast rule either
uses the registered \(s=3\) or aligns \(s\) with the actual high-action variance \(v\),
\begin{equation}
 \{s=3,\ v\in\mathcal V\}
       \ \cup\ \{s=v\in\mathcal S\},
 \qquad \mathcal S=\mathcal V=[2.9,3.1],
 \label{eq:policy-catalogue}
\end{equation}
and the \(R\) independent reference contests share this rule and the
evaluation cost distribution \(F\) from the stable class of
Section~\ref{sec:natural-robustness}. At a fixed, possibly unknown panel, the
logs retain only interim contrasts and actions. Each action records whether
the cost is at most its gain, a current-status observation
\citep{GroeneboomHendrickx2018_CurrentStatusRegression} with an unknown
monotone link \citep{Cosslett1983_BinaryChoice}. The minimax order
over \eqref{eq:policy-catalogue} is \(1+H\) for every \(R\). A lower-bound
path in the registered branch varies \(v\) and the evaluation qualities
at fixed \(F\), leaving the reference log law unchanged. For the
upper bound, take the interval hull of the recovery intervals over the
admissible exponents and both branches of the catalogue.
At aligned truths, \(v\) enters the action probabilities through
\(s=v\). One common connected interval honest over
both rules has risk at most
\(C[1+H\{W_\beta+W_s+\Pr(\widetilde A_R=1)\}]\), where \(W_\beta,W_s\)
are the mean widths of the exponent and forecast regions and
\(\widetilde A_R=1\) indicates that the reference test retains the
registered rule. All three quantities use the reference law at that
aligned truth. The test controls false exclusion for every \(R\), even
for atomic costs (Supplement Theorem~\supnum{thm:policy-learning}).
With \(\beta\) known, fix a cost law, a reference panel and an aligned forecast near \(s=v=3\).
Among sets honest over both rules, the optimal order on either domain is
\(1+H\{\rho_R^{\rm align}+\tau_N(\alpha)\}\), attained by an interval designed
for this point. Here \(\rho_R^{\rm align}\) measures the precision available
from \(F\) at attainable gains, and \(\tau_N(\alpha)\) is the infimum of
type~II errors at this point over level-\(\alpha\) tests of the
composite registered branch using only the logs, with \(N=R+1\) (Supplement
Section~\supnum{supp:policy-statements}). This testing cost relates to honest
adaptation \citep{CaiLow2004_Adaptation,HoffmannNickl2011_AdaptiveBands} and
pointwise test inversion \citep[Theorem~3.2]{ArmstrongKolesar2018_OptimalInference}.
At \(s=v=3\) the reference laws coincide, giving \(\tau_N(\alpha)=1-\alpha\)
and risk of order \(1+H\).

\section{Discussion}
\label{sec:discussion}
At the three-unit benchmark, retaining one interim score lets
measured reference contests reduce full-record risk to the known-mechanism
order. At fixed confidence and large \(H\), this requires \(R+1\gtrsim H^2\)
(Theorem~\ref{thm:natural-coarse}).
A controlled assessment can disclose the exact interim gaps
\(Y-(\max_iY_i)\mathbf1\) and the final totals \(X\).
These are equivalent to the coarse archive \((P_KY,X)\). One labeled
interim score in levels completes the full archive.
An independent known-zero reference panel on the same score scale
can record interim contrasts, actions and high-action second-stage
scores to learn \((\beta,v)\) at the known forecast. If the high-action
variance is unknown, reference gaps and action logs alone leave full-record
risk of order \(1+H\) for every \(R\) in the Gaussian benchmark
(Corollary~\ref{cor:natural-full-variants}(ii)). In
Theorem~\ref{thm:natural-coarse}(b), the evaluation and reference
action kernels and joint densities may differ. In
Section~\ref{sec:policy-learning}, contrast and action logs calibrate
an aligned forecast, with a cost for distinguishing it from the
registered rule.

Above the variance cutoff, attaining the known-mechanism order as
\(H\Delta_v\) grows requires \(R+1\gtrsim(H\Delta_v)^2\) at
each fixed independent error law and in the worst case over the
joint class (Theorem~\ref{thm:natural-threshold}(a)--(b)).
Residual signs are immaterial to the Gaussian variance pivot. In
the fixed shared-density comparison at the cutoff, retaining them makes
the tail information needed for bounded risk at \(f_*\) identifiable (Supplement
Section~\supnum{supp:critical-fixed-law}).
For growing \(K\), attaining the known-mechanism order \(b_K\) with full records on the selected-shortfall
domain requires \(1+R\mu_K(\beta)\gtrsim H^2/\log(eK)\)
(Theorem~\ref{thm:natural-dimension}). One label contributes \(\mu_K(\beta)/K\)
high actions on average per zero-panel contest.

For the same coverage requirement and calibration archive, a
deterministic deletion cannot decrease optimal risk. Enveloping the
recovery centers over an independent calibration region adds to the
interval length at most the region's diameter times a Lipschitz bound
for the center. In this model, the winner-conditioned geometry and
score law give a matching deletion lower bound and control the
center's Lipschitz constant.
The sub-Gaussian example and the fixed-law cutoff show how the error
tails affect conditional expected measure with three units.
\citet[Theorem~10]{TibshiraniEtAl2018_UniformSelective} show how
non-Gaussian tails can invalidate a Gaussian-based selective pivot as
dimension grows.

For fixed \(K\) at \(s=3\), a rational Gaussian mechanism rectangle
satisfying Assumption~\ref{ass:natural-rectangle} admits offline
certification of a conservative radius (Supplement
Section~\supnum{supp:nat-one-center}). Supplement
Section~\supnum{supp:nat-coarse-lower} gives the analytic three-unit
construction for joint log-increment errors.
Given the winner, radius and reference rectangle, computing the
endpoints in \eqref{eq:natural-set} takes \(O(K\log K)\)
operations. Open cases include the coarse order at \(K=4\), broader cost and forecast classes,
the intermediate diameter range \(c_0b_K<H<C_0b_K\), and sharper
orders under more general joint tails.

\section*{Statement on AI use}
OpenAI Codex and Claude (Anthropic) assisted with language editing and proof
review. The authors checked all results and are responsible for the manuscript.

\appendix
\section{Proofs for the Gaussian comparisons}
\label{app:gaussian-proofs}
\setcounter{equation}{0}
\renewcommand{\theequation}{A.\arabic{equation}}
\renewcommand{\theHequation}{app.\arabic{equation}}

\subsection{Proof of Proposition~\ref{prop:classical-obstruction}(iii)}
\label{app:hoff-tokdar}
\begin{proof}
Choose \(i\) with \(B_i=0\) and \(b=a_i\ne0\). Put \(n=e_j-e_i\), \(D=n^\top X\), \(T=X_j\) and \(\sigma^2=\Sigma_{jj}>0\). From any \(\theta_0\), the tilt \(-tD\) gives the Gaussian mean \(\theta_t=\theta_0-t\Sigma n\) and target \(\theta_{0,j}-tb\), also for singular \(\Sigma\) by the Gaussian moment generating function. Thus \(Q_t=\Pr_{\theta_t}(\cdot\mid E_j)\) satisfies
\[
 \frac{dQ_t}{dQ_0}=\frac{e^{-tD}}{Z_t},\qquad
 Z_t=\mathbb{E}_{Q_0}e^{-tD}.
\]
Since \(M\Sigma n=0\), the independent record \(U\) has unchanged law. Appending $U$ or a draw from a common kernel given the retained record preserves the likelihood ratio. The density \(f\) of \(D>0\) under \(Q_0\) is its marginal Gaussian density times the probability of positive remaining gaps given \(D=d\), divided by \(\Pr_{\theta_0}(E_j)\). The gap covariance is nonsingular, so this conditional orthant probability is continuous and positive at zero (one for \(K=2\)). Hence \(f\) is bounded and \(f(0+)>0\).

Consequently for large \(t\), \(Z_t\ge c_0/t\), by integrating over
\((0,1/t)\), and \(dQ_t/dQ_0\le t/c_0\). For \(h\le t\le2h\), define
\(A_h=\{0<D\le B_0/h\}\). Integrating \(e^{-td}f(d)\) past \(B_0/h\)
gives \(Q_t(A_h^c)\le (\|f\|_\infty/c_0)e^{-B_0}\).
Choose \(B_0\) so this is at most \((1-\alpha)/2\). Honesty implies
\(Q_0(\theta_{t,j}\in C,A_h)\ge c_0(1-\alpha)/(4h)\)
on that range of \(t\). Its target image \(I_h\) has length \(|b|h\),
so Tonelli's theorem gives
\[
 \mathbb{E}_{Q_0}\bigl[\operatorname{Leb}(C\cap I_h)\mathbf 1_{A_h}\bigr]
 \ \ge\ c_1,\qquad c_1=|b|c_0(1-\alpha)/4.
\]
Since \(Q_0(A_h)\le B_0\|f\|_\infty/h\) and the intersection has
measure at most \(|b|h\), splitting at width \(\kappa h\) gives
\[
 c_1\le \kappa B_0\|f\|_\infty
       +|b|h\,Q_0\{\operatorname{Leb}C\ge\kappa h,A_h\}.
\]
Fix \(\kappa>0\) so the first term is at most \(c_1/2\) and take \(h=2x/\kappa\).
Then \(0<D_{(1)}\le D\le B_0/h\) on \(A_h\) under \(Q_0\), which proves
the localized bound. Integrating the width tail under \(Q_0\)
gives infinite conditional expected measure.

\emph{Matching interval.}
Let \(X^\perp=X-(\Sigma e_j/\sigma^2)T\) and
\(\widetilde a_i=a_i/\sigma^2\). Zero covariance and joint Gaussianity
give \(T\perp X^\perp\), including for singular \(\Sigma\).
Apply \citet[Lemma~5.1, Theorem~5.2 and Section~6]{LeeSunSunTaylor2016_PostSelectionLasso}
with direction \(e_j\) and winner polyhedron \(-N^\top X\le0\)
(ties are null). The inequalities \(\widetilde a_i T>(X^\perp)_i\)
give the truncation \((l,u)\) at fixed \(X^\perp\). Equal-tailed
inversion at \(q=\alpha/2\) has exact \(1-\alpha\) coverage given
\(X^\perp,E_j\), hence given \(E_j\).

For a bound uniform in the truncation endpoints
\citep[cf. the fixed-endpoint limit in Lemma~A.4]{KivaranovicLeeb2021_ConditionalLength},
take an accepted \(\mu<T\) and put \(z=(T-\mu)/\sigma\) and
\(m_-=\min\{1,(T-l)/\sigma\}\). Dropping \(u\) and raising \(l\)
to \(T-\sigma m_-\) increases the upper tail at \(T\). Shifting the
normal tail integral gives
\(q\le\bar\Phi(z)/\bar\Phi(z-m_-)\le e^{-m_-z+m_-^2/2}\).
Apply the reflected bound for \(\mu>T\). The width is at most
\[
 C_\alpha\sigma\{1+\sigma/(T-l)+\sigma/(u-T)\},
\]
with zero reciprocal for infinite distances. Each finite endpoint distance is the minimum of \((X_j-X_i)/|\widetilde a_i|\) over the corresponding signs (positive for \(T-l\), negative for \(u-T\)). Hence the width is at most \(C_{\alpha,\Sigma}(1+D_{(1)}^{-1})\). Bounded marginal gap densities and a union bound divided by \(\Pr_\theta(E_j)>0\) give \(\Pr_\theta(0<D_{(1)}\le\epsilon\mid E_j)=O_\theta(\epsilon)\), proving the \(O_\theta(x^{-1})\) width tail.

\end{proof}

\subsection{Proof setup for Theorem~\ref{thm:natural-coarse}(a)}
\label{app:reference}

Fix \(0<\alpha<1\) and \(K=3\) for the rest of the appendix. Constants
may depend on \(\alpha\) and the mechanism rectangle, and are uniform
in \(H\), \(R\), and the quality vector. The proof uses independent
Gaussian stages and the stated independent power-cost action rule.
Put \(W_j=\{x:x_j\ge x_i\ \forall i\}\),
\(D=\operatorname{dist}(\theta,W_j)\), and \(h_j=\max_i\theta_i-\theta_j\).
We have \(h_j/\sqrt 2\le D\le h_j\) by comparing a maximum-quality
coordinate to \(j\), or by raising only \(\theta_j\) to the largest
quality. Denote the action profile by \(U\). For \(u\in\{L,H\}^K\),
put \(w_i=1\) or \(v\) according to \(u_i\).
Write \(P_{i,s}\) for the energy in \eqref{eq:natural-energy} with
own variance \(s\), \(c_{i,s}\) for its minimizing crossing and
\(q_{i,s}=(y_i-c_{i,s})/s\). The fixed-\(s\) calculation uses \(s=3\).
We will also use the forecast bounds below for \(s\in[2.9,3.1]\)
when checking strict gaps in the lower bounds. Write \(\mathcal S=[2.9,3.1]\), \(s_-=2.9\),
\(\bar s=3.1\), and let \(\bar v=v_+\), \(\underline v=v_-\) in the
upper-bound calculations.

\paragraph*{Two Gaussian bounds}
Let \(V\sim N(0,\Sigma)\) and suppose \(q=\Sigma^{-1}g\) has positive
entries. Put \(F=g^\top\Sigma^{-1}g/2\). Translating the density by \(g\) gives
\[
 \Pr(V\ge g)=\frac{e^{-F}}{(2\pi)^{d/2}|\Sigma|^{1/2}}
          \int_{w\ge0} e^{-q^\top w-w^\top\Sigma^{-1}w/2}\,dw .
\]
The integral is at most \(\prod_i q_i^{-1}\) and at least that
product times
\(\exp\{-\|\Sigma^{-1}\|_{\rm op}\sum_i q_i^{-2}\}\).
For the lower bound, divide by the product and apply Jensen's
inequality under independent \(\operatorname{Exp}(q_i)\) laws.
Thus the upper bound is asymptotically exact when
\(\min_i q_i\to\infty\) for fixed \(\Sigma\). For a Gaussian
restricted to a convex set, the whitened deviation about the
constrained mode is stochastically bounded in norm by \(\chi_d\).
More generally, on each feasible ray about a constrained mode of
an \(m\)-strongly convex energy \(V\), \(V(p+r\omega)-mr^2/2\) is
nondecreasing in \(r\ge0\). With an \(L\)-Lipschitz additive log tilt,
the ratio of the radial density to
\(r^{d-1}\exp(-mr^2/2+Lr)\) is nonincreasing on the ray and zero beyond
it. Normalizing gives stochastic domination, also after mixing rays.
We will use the resulting Gaussian tail for bounded \(L\).

\paragraph*{Forecast energies and strict trailers}
On a cell with active rival set $I$, $m=|I|$ and
$S_I=\sum_{k\in I}y_k$, the minimizing crossing and its derivatives are
\begin{equation}
 \begin{gathered}
 c_{i,s}=\frac{y_i+sS_I}{1+ms},\qquad
 q_{i,s}=\frac{my_i-S_I}{1+ms},\\
 \partial_iP_{i,s}=q_{i,s},\qquad
 \partial_kP_{i,s}=(y_k-c_{i,s})_+\quad(k\ne i).
 \end{gathered}
 \label{eq:policy-native-gradient}
\end{equation}
The cell Hessian \(\operatorname{diag}(a)-aa'/\sum a\), with own weight
\(1/s\) and active rival weights one, lies between zero and the identity.
The gradients agree at cell boundaries. Thus \(P_{i,s}\) is convex with
one-Lipschitz gradient, \(\|\nabla P_{i,s}\|^2\le2P_{i,s}\), and both
\(P_{i,s}\) and its \(y\)-gradient are jointly continuous in \((y,s)\).

For $d_i=\max_k y_k-y_i$, retaining only a largest rival for the lower
bound and choosing $c=\max y$ for the upper bound gives
\begin{equation}
 \frac{d_i^2}{2(s+1)}\le P_{i,s}(y)\le\frac{d_i^2}{2s}.
 \label{eq:policy-native-deficit}
\end{equation}
The Gaussian radius comparison
about the whitened winner projection bounds the residual by \(\chi_K\).
The Gaussian mean-score identity,
and the lower bound one on the forecast variances,
give
\[
 \|\nabla\log\Psi_s(i;y)+\nabla P_{i,s}(y)\|\le\sqrt K.
\]
An interior box of radius $c_K/(1+d_i)$ next to the projection, together
with the projection Chernoff bound, gives uniformly for $1\le s\le\bar s$
\begin{equation}
 c_K(1+d_i)^{-K}e^{-P_{i,s}}
       \le\Psi_s(i;y)\le e^{-P_{i,s}}.
 \label{eq:policy-native-projection}
\end{equation}
The crossing equation implies
$c_{i,a}-y_i\ge a d_i/(a+1)$. Envelope differentiation in $a$ and
integration from one to $s$ yield
\begin{equation}
 P_{i,1}-P_{i,s}
  \ge\frac{s-1}{4(s+1)}d_i^2
  \ge\frac{s_--1}{4(s_-+1)}d_i^2.
 \label{eq:policy-native-forecast-gap}
\end{equation}
Thus, for fixed $D_K,C_K$ uniform on the entire box,
\begin{equation}
 d_i\ge D_K\ \Longrightarrow\
 G_{i,s}\ge\tfrac12\Psi_s(i;y)>0,
 \qquad
 \|\nabla\log G_{i,s}+\nabla P_{i,s}\|\le C_K.
 \label{eq:policy-native-trailer}
\end{equation}
Indeed, $\Psi_1/\Psi_s$ and its gradient are bounded by a polynomial
in $1+d_i$ times $e^{-c d_i^2}$ for a fixed $c>0$, using
\eqref{eq:policy-native-projection}. These bounds remain uniform when
other rivals have arbitrarily low public scores.
\par\medskip\noindent\textbf{The support faces are uniform in $s$.}
For an action profile $u$, define the macro support
\begin{equation}
 \mathcal D_u=
 \{\max_{i:u_i=L}y_i\ge\max_{i:u_i=H}y_i\}
 \ \cup\ \{\text{at least three coordinates attain }\max y\}.
 \label{eq:policy-native-support}
\end{equation}
With \(\max\varnothing=-\infty\), the first part is empty if all
actions are high and unrestricted if all are low. The support is a
finite union of closed polyhedra, independent of \(s\).
For the forecast interval \(\mathcal S\), suppose a public
maximum is high and has positive actual response weight. If
$\delta$ is its gap to its nearest rival, the high loss to
that rival and a union bound for the low forecast give
\[
 \Psi_s-\Psi_1
 \le-\bar\Phi\{\delta/\sqrt{s+1}\}
            +(K-1)\bar\Phi(\delta/\sqrt2).
\]
Since $s+1\ge39/10>2$, positivity forces $\delta\le C_K$ uniformly
in $s$. Let $d$ be the gap to the third public coordinate. Write the
gain as its nonpositive two-person contribution minus $D_s$ plus
$D_1$, where $D_a$ is the probability of beating the nearest rival
but losing to a weaker one under own variance \(a\).
For a weaker rival at gap \(d'\ge d\), the centered gaps (own minus
nearest, weaker minus own) have covariance
\(\bigl(\begin{smallmatrix}a+1&-a\\-a&a+1\end{smallmatrix}\bigr)\)
and threshold \((-\delta,d')\). Both precision-weighted thresholds
are positive for large \(d'\), since \(\delta\le C_K\).
The Gaussian orthant bound above gives Gaussian exponent
\(a_*d'^2+O_K(d'+1)\), with \(a_*=(a+1)/\{2(2a+1)\}\)
and a factor of order \((1+d')^{-2}\).
Sum for \(a=1\) over weaker rivals and retain the closest for \(a=s\).
Since \(a_*(1)=1/3\) and \(a_*(s)\le39/136\), the uniform rate gap
is \(19/408\). A sufficiently large third gap would make the gain
negative. Raising the nearest two rivals to the public maximum
therefore rounds every positive-weight point to
$\mathcal D_u$ within a fixed distance. Public low maxima already
belong to its first part.

The converse support assertion follows from a stronger rank property.
If at least two rivals have public scores no smaller than $Y_i$, then
the signed gain of $i$ is strictly positive. More quantitatively, with
$d_i=\max_kY_k-Y_i$ and $b=\sqrt{\log(eK)}$,
\begin{equation}
 G_{i,s}(Y)\ge c\exp\{-C(d_i+b)^2\},\qquad s\in\mathcal S.
 \label{eq:policy-native-rank-gain}
\end{equation}
\hypertarget{proof.relative-rank-gain}{}%
Translate \(Y_i\) to zero and write
\(D_w(c)=\int_c^\infty\phi_w(t)\Phi(t)^2\,dt\).
The signed density in \(D_s-D_1\) changes sign only at
\(\pm r_s=\pm\sqrt{s\log s/(s-1)}\), with \(r_s>1\).
At \(-\infty\) the Gaussian angle formula gives
\[
 D_s(-\infty)-D_1(-\infty)
 =\frac{\arcsin(s/(s+1))-\arcsin(1/2)}{2\pi}\ge\frac{297}{8000}.
\]
Use \(s/(s+1)\ge7/10\), \(\arcsin x\ge x+x^3/6\) and \(\pi\le22/7\).
The part below \(-r_s\) is at most \(\frac12\Phi(-1)^2<1/32\).
The derivative signs therefore give \(D_s(c)>D_1(c)\) for every
finite \(c\). The ratio \(D_1/D_s\) tends uniformly to zero at
\(+\infty\) by the normal tail bounds, and to a value uniformly
below one at \(-\infty\). Compactness gives
\(D_1\le(1-\varepsilon_*)D_s\) for \(s\in\mathcal S\).
For the two rival scores \(A,B\ge0\), multiply both integrands by
\(\Phi(t-A)\Phi(t-B)\prod_k\Phi(t-y_k)/\Phi(t)^2\), where the product
is over the remaining rivals. This factor is nondecreasing by the
reverse Mills ratio. Integration over its Stieltjes measure gives
\(\Psi_1\le(1-\varepsilon_*)\Psi_s\).
Finally, forcing the own forecast score above \(d_i+3b\)
and all rival forecasts below it gives
\(\Psi_s\ge\tfrac12\bar\Phi((d_i+3b)/\sqrt s)\) by a union bound.
This proves \eqref{eq:policy-native-rank-gain}.

Thus only the first two public ranks can have zero signed gain.
For each unit \(i\) at a public maximum shared by at least three units,
\begin{equation}
                    G_{i,s}\ge cK^{-C}.
 \label{eq:policy-native-triple}
\end{equation}
A global bound on the Gaussian public-coordinate derivatives
preserves half this floor in a full-dimensional neighborhood
of polynomially small radius in $K$.
A low-led face can instead
be made strictly positive by lowering every high public score a
fixed amount. Thus all required macro faces are approachable.

\paragraph*{Reference information at fixed confidence}
Put \(g_*=\operatorname{TV}\{N(0,3),N(0,1)\}<1\), where
\(\operatorname{TV}(P,Q)=\sup_A|P(A)-Q(A)|\) throughout.
Since every rival CDF product is between zero and one,
\(G_i\le g_*\), and therefore
\begin{equation}
1-G_i^\beta\ge\rho:=1-g_*^{\beta_-}>0.
\label{eq:nat-low-floor}
\end{equation}
In calibration the logs depend on \(\beta\), not on the actual \(v\).
Let \(\mu_K(\beta)=\mathbb E_\beta\sum_i\mathbf1\{A_i=H\}\).
It is bounded away from zero: a public neighborhood of a three-way tie
has positive Gaussian probability and positive gains, uniformly in
\(\beta\). Given all logs, high-action future residuals are independent
\(N(0,v)\); given also \(S_H\) they are uniform on the sphere of radius
\(S_H^{1/2}\) in \(\mathbb R^{N_H}\) (empty at \(N_H=0\)), a law free of
\(v\), so \((N_H,S_H)\) loses no information.

For one actual calibration episode define
\(D_L(\beta\Vert\beta')=
 \mathbb{E}\sum_i\operatorname{KL}\{\operatorname{Ber}(G_i^\beta)
 \Vert\operatorname{Ber}(G_i^{\beta'})\}\), with zero gains contributing
zero. Let \(\mathcal K_{\beta,v}\) be the law of the retained interim contrasts, actions and high-action second-stage scores from one known-zero reference contest. The product law satisfies
\begin{equation}
\operatorname{KL}(\mathcal K_{\beta,v}^{\otimes R}
       \Vert\mathcal K_{\beta',v'}^{\otimes R})
=R\left[D_L(\beta\Vert\beta')+
 \frac{\mu_K(\beta)}2\{v/v'-1-\log(v/v')\}\right].
\label{eq:nat-cal-kl}
\end{equation}
The Bernoulli KL is bounded by its chi-square divergence.
For \(g=G_i>0\) and \(|\beta-\beta'|\le\beta_-/2\), the mean-value
bound on \(g^\beta-g^{\beta'}\) and \eqref{eq:nat-low-floor}
give a bound \(C|\beta-\beta'|^2g^{\beta_-/2}\log^2g\).
Thus \(D_L\le C_K|\beta-\beta'|^2\) locally. The Gaussian variance
term is bounded by \(C|v-v'|^2\).

We use the following count bound throughout. If \(n\) dominates a sum of
\(R\) independent indicators with probabilities bounded away from zero,
Hoeffding gives \(\Pr(n<cR)\le Ce^{-cR}\). Using the prior width on this event,
a conditional mean width \(O(\min\{1,\sqrt{\ell/(n+1)}\})\) thus gives
\(O(\min\{1,\sqrt{\ell/(R+1)}\})\) for \(\ell\ge1\), also with
\((n-1)_+\) in place of \(n\). At \(R=0\) use the prior.

Choose an all-tie contrast box \(B\) on which \(0<a\le G_1\le b<1\),
using \eqref{eq:policy-native-triple} and the global derivative bound.
Its Gaussian probability \(p_B>0\) is mechanism independent. The box
bounds the slope below; the inversion uses all actions. For \(R>0\), set
\begin{align*}
N_B&=\sum_r\mathbf1_B(P_KY_r),\\
T_R&=(KR)^{-1}\sum_{r,i}\mathbf1\{A_{ri}=H\},\\
p_R(\beta)&=(KR)^{-1}\sum_{r,i}G_i(Y_r)^\beta,
\end{align*}
with zero gains contributing zero. Conditional on the retained
contrasts, all \(KR\) cost indicators are independent. Hoeffding's inequality \citep{Hoeffding1963_Bounded} therefore gives
\[
\Pr(|T_R-p_R(\beta)|>t_R\mid(P_KY_r)_r)\le\delta_\beta,
\qquad t_R=\sqrt{\frac{\log(2/\delta_\beta)}{2KR}}.
\]
The curve is strictly decreasing whenever at least one gain is positive.
In particular, \(N_B>0\) gives
\(|p_R'|\ge a^{\beta_+}|\log b|N_B/(KR)\). Project \(T_R\pm t_R\)
onto its range and invert, reversing the endpoints to obtain
\(\widehat I_\beta\). At \(R=0\), or for an identically zero curve, use the
whole exponent interval. The set is nonempty on every archive and has
the stated conditional coverage. On \(N_B\ge p_BR/2\) the slope
bound gives width at most \(Ct_R\), hence mean width
\(O((R+1)^{-1/2})\) at fixed \(\delta_\beta\).
For \(n=N_H>0\), use
\[
\widehat I_v=\left[\Pi_{[v_-,v_+]}\frac{S_H}{q_{n,1-\delta_v/2}},
           \Pi_{[v_-,v_+]}\frac{S_H}{q_{n,\delta_v/2}}\right],
\]
where \(q_{n,t}\) is a \(\chi_n^2\) quantile. Endpoint projection keeps the endpoints ordered on every archive and retains any admissible variance already covered. At \(n=0\) use \([v_-,v_+]\). Chebyshev's inequality puts both quantiles within
\(2\sqrt{n/\delta_v}\) of \(n\). For \(n\ge16/\delta_v\) the width is
\(O_{\delta_v}(S_H n^{-3/2})\), with \(\mathbb{E}(S_H\mid\mathrm{logs})=nv\).
The prior caps the width at smaller counts. The count \(N_H\)
dominates the high-action count for a fixed label on \(B\),
whose success probability is at least \(p_Ba^{\beta_+}\).
The rectangle has coverage \(1-\delta_\beta-\delta_v\) or greater
and mean diameter \(O((R+1)^{-1/2})\) over all archives.
Use \(\delta_\beta=\delta_v=\alpha/4\) and call this rectangle
\(\widehat{\mathcal E}_R\).

\subsection{Matching upper bounds}
\label{app:record-upper}

\paragraph*{Energy of the selected law}
Write \(f_u(y,x)\) for the unnormalized profile subdensity,
\[
 \begin{aligned}
 f_u(y,x)&=(2\pi)^{-K}\prod_i w_i^{-1/2}
 \prod_{i:u_i=H}G_{i,s}(y)^\beta
 \prod_{i:u_i=L}\{1-G_{i,s}(y)^\beta\}\\
 &\quad{}\times\exp\!\left\{-\frac12\sum_i(y_i-\theta_i/2)^2
        -\frac12\sum_i\frac{(x_i-y_i-\theta_i/2)^2}{w_i}\right\}.
 \end{aligned}
\]
The full selected law has density \(\sum_u f_u/p_j\) on \(W_j\)
with \(p_j=\sum_u\int_{x\in W_j} f_u\). It induces the coarse law by
projection. Define the energy and its macro minimum by
\begin{equation}
 \begin{aligned}
 E_u^s(y,x)&=\frac12\sum_i(y_i-\theta_i/2)^2+
   \frac12\sum_i\frac{(x_i-y_i-\theta_i/2)^2}{w_i}
       +\beta\sum_{i:u_i=H}P_{i,s}(y),\\
 J_s&=\min_{u,\ y\in\mathcal D_u,\ x\in W_j}E_u^s(y,x).
 \end{aligned}
 \label{eq:policy-native-energy}
\end{equation}
Here \(\mathcal D_u\) is the union of polyhedra in
\eqref{eq:policy-native-support}. On the actual support
\(f_u\le C e^{-E_u^s}\) by \eqref{eq:policy-native-projection}.
For \(s=3\) let \(F_i=P_{i,3}\), \(E_u=E_u^3\) and \(J=J_3\).
In the upper bound take \(\mathcal P=\{(\beta,3,v):(\beta,v)\in\mathcal E\}\).
The three strict margins used below,
\(3v-5-\beta v/3>0\), \(12-\beta v(v-1)>0\) and \(2v-3>0\),
hold uniformly by Assumption~\ref{ass:natural-rectangle}.

The all-low Gaussian projection gives \(J_s\le D^2/4\).
The Gaussian part gives uniform strong convexity in \((y,x)\).
The energy is continuously differentiable with uniformly Lipschitz
gradient and \(\|\nabla E_u^s\|\le C\sqrt{E_u^s}\).
For each support cell enlarge it to contain the fixed-distance
neighborhood from the rounding bound. Intersect its product
with the final winner cone. The resulting finitely many convex
polyhedra can be chosen by increasing the constants in their linear
inequalities. In the present case these inequalities are pairwise
score orderings or triple equalities. Rounding to the original
cell at fixed \(x\) costs bounded displacement. At a minimum with
energy at most \(J_s\) the rounding increases energy by at most
\(C(D+1)\). Hence every enlarged cell has minimum \(m\ge J_s-C(D+1)\).
Strong convexity bounds the integral of \(e^{-E_u^s}\) there by
\(C e^{-m}\), using the quadratic lower bound about the constrained
minimizer.

For the reverse bound, start at a macro minimizer. If there is a
low top, lower each high score far enough to make it a strict trailer
by more than the fixed constant in \eqref{eq:policy-native-trailer}.
If there is no low top, all three scores tie and all gains are
positive by \eqref{eq:policy-native-triple}. Raise \(X_j\) by a fixed
amount and integrate on a fixed small ball in the strict winner
event. All low probabilities are bounded below by \(\rho_0>0\)
since \(G_{i,s}\le{\rm TV}\{N(0,s),N(0,1)\}<1\), uniformly for
\(s\in[2.9,3.1]\). Each high factor on the ball is bounded below by
\(c(1+D)^{-C} e^{-\beta P_{i,s}}\) by the strict-trailer or triple-tie
bound. The perturbation increases energy by \(O(D+1)\).
Consequently
\begin{equation}
 c e^{-J_s-C(D+1)}\le p_j\le C e^{-J_s+C(D+1)} .
 \label{eq:policy-native-normalizer}
\end{equation}
On any enlarged cell, retaining half of \(E_u^s-m\) in the integral
bounds the mass of \(E_u^s>J_s+\delta D^2\) by
\(C e^{-J_s-\delta D^2/2+C(D+1)}\). Dividing by \(p_j\) gives
\begin{equation}
 \Pr(E_U^s>J_s+\delta D^2\mid E_j)
 \le C_\delta e^{-c_\delta D^2+C_\delta(D+1)}.
 \label{eq:policy-native-low-energy}
\end{equation}

\par\medskip\noindent\textbf{Weak rivals and uniform localization.}
Translate $\theta_j=0$. On $E_u^s\le D^2/2$,
\[
 |Y_i-\theta_i/2|\le D,\qquad
 |X_i-Y_i-\theta_i/2|\le\sqrt{\bar v}\,D.
\]
Choose
\[
 c_1=\max\{20,5+2\sqrt{(\bar s+1)/\beta_-}\},\qquad
 c_2=c_1+10+2\sqrt{\bar v}.
\]
If $\theta_i<-c_1D$ and $u_i=H$, its public deficit is at least
$(c_1/2-2)D$, so \eqref{eq:policy-native-deficit} gives
\[
 \beta P_{i,s}\ge
 \frac{\beta_-(c_1/2-2)^2}{2(\bar s+1)}D^2>D^2/2,
\]
a contradiction. If $\theta_i<-c_2D$, it is low, its public score is
below $-(c_2/2-1)D$, and every high crossing is above
$-(c_1/2+1)D$. It enters no macro forecast rate or public maximum.
Its future constraint is inactive: its future mean is below
$-(c_2-1)D$, while the target future mean is at least $-D$.
The corresponding actual-score gap is at least
$(c_2-2-2\sqrt{\bar v})D>0$. At a global minimizer its coordinates equal their means. Removing
the unit preserves $D$ and gives the reduced minimum at most $J_s$.
Adding it at its means to a reduced minimizer gives the reverse
inequality.
At actual low-energy points this deletion removes only nonnegative
Gaussian energy; it is a reduction of the macro problem only.

Write $I$ for a retained index set containing $j$ and let $W_j^I=\{x\in\mathbb R^I:x_j\ge x_i\text{ for every }i\in I\}$. The remaining normalized quality vectors lie in finitely many compact cores
\[
 \vartheta_j=0,\qquad\operatorname{dist}(\vartheta,W_j^I)=1,
 \qquad-c_2\le\vartheta_i\le\sqrt2,
 \qquad(\beta,s,v)\in\mathcal P.
\]
The upper bound \(\sqrt2\) follows by retaining one higher-quality rival.
The supports and winner cones are closed and parameter independent. The
energies are continuous and uniformly coercive; evaluating nearby energies
at a limiting minimizer gives upper semicontinuity of their minima. Thus
any sequence with vanishing support distance and energy excess has a
subsequence converging to a global minimizer. The minimizer graph is compact,
including all profiles at crossings and all forecasts in the parameter set \(\mathcal P\).
Consequently a continuous positive feature has a common positive lower bound,
and a feature vanishing on all minima is uniformly small, on a sufficiently
small low-energy neighborhood. Actual points scaled by \(D\) have rounding
error \(O(1/D)\), so the same conclusion holds for large \(D\).

\par\medskip\noindent\textbf{Geometry at every global macro minimum.}
For fixed $(u,Y)$ let $X$ minimize future Gaussian energy on $W_j$.
Put $t=X_j$ and
\[
 \mu_i=\frac{X_i-Y_i-\theta_i/2}{w_i},\qquad\nu=\mu_j.
\]
The projection conditions are
\begin{equation}
 \sum_i\mu_i=0,\qquad\nu\ge0,\qquad
 \mu_i\le0\ (i\ne j),\qquad X_i<t\Longrightarrow\mu_i=0,
 \qquad\|\mu\|\le\sqrt2\nu.
 \label{eq:policy-native-flux-relations}
\end{equation}
Since $J_s\le D^2/4$ and $X\in W_j$,
\[
 D\le\|\theta-X\|\le D/\sqrt2+\bar v\sqrt2\nu,
 \qquad J_s\ge\nu^2/2.
\]
Thus, when $D>0$,
\begin{equation}
 \frac{1-1/\sqrt2}{\bar v\sqrt2}D
          \le\nu\le D/\sqrt2.
 \label{eq:policy-native-flux}
\end{equation}

First suppose that a high target is a public maximum,
$Y_j=q=\max Y$. A lower high unit with zero future multiplier can
be flipped to low at zero Gaussian cost, strictly removing its
positive forecast rate and preserving support. A lower high unit with
negative multiplier has $X_i=t$ and
\[
 \theta_i-\theta_j=2(q-Y_i)+2v(\nu-\mu_i)>0.
\]
Swapping its public score with the target preserves the sum of high
forecast rates and support. Its Gaussian energy change is
\[
 -\frac{v-1}{2v}(\theta_i-\theta_j)(q-Y_i)<0.
\]
Both are contradictions. Thus all high units are in the top cluster
$T$, and their forecast rates and gradients vanish.

Write $B_0=2q-t$ and let $A_i$ be the public derivative at a top unit.
Substitution of \eqref{eq:policy-native-flux-relations} gives
\begin{equation}
 A_i=B_0+(t-X_i)+(v-1)\mu_i\mathbf1\{u_i=H\},
 \qquad0=\sum_{i\in T}A_i.
 \label{eq:policy-native-top-score}
\end{equation}
The sum of high multipliers at the top is nonnegative, so $B_0\le0$.
An active low unit outside $T$ would have free public stationarity
$2Y_i-t=0$, forcing $B_0=2(q-Y_i)>0$. There is no such unit, and
$A_j=B_0+(v-1)\nu$.

If $A_j>0$, lowering $Y_j$ decreases energy to first order, with only
a quadratic new forecast cost, whenever a low top remains or at
least three other high tops remain. In the remaining configuration
there are exactly three high tops and no low top. An inactive rival
may be flipped to low at zero cost, after which the same lowering is
admissible. Otherwise all three are active, no outside unit is active,
and \eqref{eq:policy-native-top-score} gives $B_0=0$.
Flip the rival of smaller multiplier
magnitude to low. Its magnitude
is at most $\nu/2$, and its Gaussian cost is at most
$v(v-1)\nu^2/8$. Lower $Y_j$ by $z\ge0$, retaining this low top.
Choosing its public score as the forecast crossing gives
$P_{j,s}\le z^2/(2s)$. Optimizing this quadratic perturbation yields
an improvement greater than the flip cost whenever
\begin{equation}
 \frac{(v-1)^2\nu^2}{2(1+1/v+\beta/s)}
       >\frac{v(v-1)\nu^2}{8}
 \quad\Longleftrightarrow\quad 3v-5>\beta v/s.
 \label{eq:policy-native-H-flip}
\end{equation}
At $s=3$ this inequality is equivalent to
$v>15/(9-\beta)$, which holds by assumption.

If $A_j\le0$, then $B_0<0$. All active top rivals have negative
derivative, so top stationarity requires a positive-derivative inactive
top. Such a top can be lowered, after a zero-cost high-to-low flip if
necessary, whenever another low top or three high tops remain.
With a low top, the only unexcluded case has one inactive low leader
and all other inactive top derivatives nonpositive. Without a low top,
four or more high tops allow lowering while keeping a triple; with
three tops and two inactive rivals one can flip one and lower a
positive-derivative other one. Thus the only additional case has
three high tops and exactly two active high units.

For either remaining case translate $\theta_j=0$. Let $A$ be the
active high pool, $n_A=|A|\ge2$, let
$a=n_A^{-1}\sum_{i\in A}\theta_i$ and put $M_0=2q$.
All nonzero multipliers are in this pool, so
\[
 t=(M_0+a)/2,\qquad\nu=a/(2v)>0,\qquad
 A_j=(M_0-a/v)/2\le0.
\]
Active rivals have $\theta_i\ge a$, and
$\sum_{i\in A\setminus\{j\}}(\theta_i-a)=a$. Hence
$S_A:=\sum_{i\in A}(\theta_i-a)^2\le2a^2$.
Common top stationarity gives $\sum_{i\in T}\theta_i=|T|M_0$.
All nonbalancing inactive high tops have $\theta_i\ge M_0$;
the single balancing inactive top must consequently have negative
deviation of magnitude at least $n_A(a-M_0)$. Therefore
\[
 S_T:=\sum_{i\in T}(\theta_i-M_0)^2
 \ge S_A+n_A(n_A+1)(a-M_0)^2\ge S_A+6(a-M_0)^2.
\]
Each inactive top quality is at most $a$ by its zero-multiplier
condition; outside units are inactive low units at their means with
quality less than $a$. The all-low winner projection has threshold
$a$ and rate $S_A/4$. The alleged configuration has rate
$S_T/8+S_A/(8v)$, whose excess is at least
\[
 \frac{6(a-M_0)^2-(1-1/v)S_A}{8}
 \ge\frac{(v-1)(2v-3)}{4v^2}a^2>0.
\]
This also contradicts $A_j=0$. A high target is therefore a strict
public trailer; its public coordinate is free and
$\partial_{Y_j}E_u^s=0$ at every macro minimum.

Now suppose two low units, including the
target, tie at final score $t$. For a low unit with $X_i=t$, the part of its Gaussian energy
depending on $Y_i$ is $Y_i^2-tY_i$, independent of its quality.
Swapping the two low public scores preserves Gaussian energy, support
and the sum of high rates. If the target is the unique low public
leader, this swap makes it a trailer and increases its positive
multiplier while decreasing the rival multiplier, preserving the
projection conditions. If another low shares its public maximum,
flipping the target to high preserves that low maximum, adds zero
forecast rate and strictly saves Gaussian energy. It remains to
consider a strict-trailer low target whose flip preserves the support.

Put
\[
 g_j=\beta\sum_{k:u_k=H}(Y_j-c_{k,s})_+,\qquad
 g_q=\beta\sum_{k:u_k=H}(q-c_{k,s})_+,\qquad q=\max Y.
\]
Free target stationarity gives $2Y_j-t+g_j=0$. With $m$ top units,
their common stationarity and
\eqref{eq:policy-native-flux-relations} give
\[
 m(2q-t+g_q)
   =-\sum_{i\in T}(t-X_i)
       -(v-1)\sum_{i\in T:u_i=H}\mu_i
   \le(v-1)\nu.
\]
Because $g_q\ge g_j$,
\[
 q-Y_j\le\frac{(v-1)\nu}{2m},\qquad
 P_{j,s}\le\frac{(v-1)^2\nu^2}{8s m^2}.
\]
Flipping the target to high saves $(v-1)\nu^2/(2v)$ and adds
at most $\beta P_{j,s}$. Its improvement is at least
\begin{equation}
 \frac{(v-1)\nu^2}{2v}
       \left\{1-\frac{\beta v(v-1)}{4s m^2}\right\}>0,
 \label{eq:policy-native-L-flip}
\end{equation}
since $4s-\beta v(v-1)>0$ by the
condition $\beta v(v-1)<12$ at $s=3$.
Only equality of final scores was used; a rival with zero multiplier
is included. Thus all other low units are strictly inactive at a
low-target macro minimum.

\par\medskip\noindent\textbf{Actual low-energy features and the own-score identity.}
Apply the compact localization proved above to the high target's
public-trailer gap and vanishing public derivative, and to the
projected final gap from every other low unit. For common $c_H,c_L>0$
and every sufficiently small $\varepsilon>0$, there are fixed
$\delta\le1/4$ and $D_0$ such that actual positive-density points with
$D\ge D_0$ and $E_U^s\le J_s+\delta D^2$ satisfy
\begin{equation}
 \begin{split}
 U_j=H:&\quad\max_{i\ne j}Y_i-Y_j\ge c_HD,
        \qquad|\partial_{Y_j}E_U^s|\le\varepsilon D,\\
 U_j=L:&\quad x_j^*(Y)-x_i^*(Y)\ge c_LD
                              \quad(i\ne j,\ U_i=L),
 \end{split}
 \label{eq:policy-native-good}
\end{equation}
where $x^*(Y)$ is the weighted future winner projection. Deleted weak
low units have still larger gaps and cannot become hidden high units
on this event.

At a high-target macro minimum, any other high public maximum is
already above the target. A high strict trailer with zero future
multiplier could be changed to low, strictly removing its positive
rate. Every remaining high trailer $i$ therefore has $\mu_i<0$
and $X_i=X_j=t$. Let $\Phi_u=\sum_{k:u_k=H}P_{k,s}$,
$g=\nabla\Phi_u$ and $\Delta=Y_i-Y_j$. Free public stationarity
gives
\[
 2\Delta+\beta(g_i-g_j)=(v-1)(\nu-\mu_i)>0.
\]
Convexity and exchange symmetry of $\Phi_u$ imply
$(g_i-g_j)\Delta\ge0$, with equality of the two gradient entries
when $\Delta=0$. Its Hessian is at most $K I$, so
$|g_i-g_j|\le K|\Delta|$. It follows that
\[
 \Delta\ge\frac{(v-1)\nu}{2+\beta K}\ge cD.
\]
Localization gives the same separation with a smaller fixed constant
at actual low-energy points. For every other high unit its crossing
is at least its own public score and therefore above $Y_j$.
Consequently
\begin{equation}
 \sum_{i:U_i=H}\partial_jP_{i,s}(Y)=q_{j,s}(Y)
 \quad\text{on this actual high-target event}.
 \label{eq:policy-native-own-score}
\end{equation}

\paragraph*{Conditional fibers for the high action}
Fix a high-target profile and condition on
$a=(X,Y_{-j})$. Write $q=\max_{i\ne j}Y_i$ and retain the half-line
\[
 I_a=\{t=Y_j\le b=q-c_HD/2\}.
\]
An observation in \eqref{eq:policy-native-good} lies at least
$c_HD/2$ to the left of $b$. The scalar energy has curvature between
fixed positive bounds, with lower bound $1+1/v$. Hence
\[
 (E_u^s)'(b;a)\ge-\varepsilon D+(1+1/\bar v)c_HD/2>0
\]
for a single sufficiently small $\varepsilon$. Its unconstrained
scalar minimum $t_0(a)$ is therefore in $I_a$. Retain the records
$a$ with this property, including all low-energy good observations.

For another high unit with $q-Y_i\ge D_K$, the relative-score bound
\eqref{eq:policy-native-trailer} holds throughout $I_a$. For a
near-top high unit, $q-Y_i<D_K$, its energy is bounded and
$\partial_jP_{i,s}=0$ throughout $I_a$ for large $D$.
Delete rival $j$ only to define the auxiliary gain
$G_{i,s}^{(-j)}(Y_{-j})$. The actual forecast integral gives
\[
 |\partial_t\Psi_a(i;y)|
 \le\int\phi_a(z-Y_i)\phi_1(z-t)\,dz
 =\phi_{a+1}(Y_i-t),\qquad a=s\text{ or }1.
\]
Integrating from $t=-\infty$, using $s+1\le\bar s+1$ and the
gap $Y_i-t\ge c_HD/2-D_K$, gives fixed $b_0>0$ with
\begin{equation}
 |G_{i,s}(t)-G_{i,s}^{(-j)}|+|\partial_tG_{i,s}(t)|
       \le C_K e^{-b_0D^2}\qquad\text{for a.e. }t\in I_a.
 \label{eq:policy-native-deleted-rival}
\end{equation}
The gain difference bound holds everywhere by continuity of the
positive-part map.

Choose $0<a_0<b_0$ and $\epsilon_D=e^{-a_0D^2}$. If any near-top
deleted gain is below $2\epsilon_D$, its actual gain is at most
$3\epsilon_D$ throughout $I_a$. The high-action probability then satisfies

\[
 G_{i,s}^\beta\le C\exp(-\beta_- a_0D^2).
\]
The forecast energy of this near-top unit is bounded, so including
this factor improves the profile envelope \(Ce^{-E_u^s}\) by
\(e^{-cD^2}\). Integrating on the enlarged cells and dividing by
\eqref{eq:policy-native-normalizer} gives discarded conditional mass
\begin{equation}
 Ce^{-cD^2+C(D+1)} .
 \label{eq:policy-native-small-gain}
\end{equation}
For the remaining conditioning records the near-top gains are at
least \(\epsilon_D\) throughout \(I_a\), with relative derivatives
at most \(Ce^{-(b_0-a_0)D^2}\). For all deep trailers the bound
\eqref{eq:policy-native-trailer} bounds the derivative of
\(\log G_{i,s}+P_{i,s}\) by a constant. Removing the low factors
temporarily, the scalar density on \(I_a\) has the form
\[
 {\bf 1}_{I_a}(t)e^{-E_u^s(t;a)}W(t;a),\qquad
 W(t;a)=\prod_{i:u_i=H}(G_{i,s}e^{P_{i,s}})^\beta .
\]
The preceding estimates give a uniform Lipschitz bound for
\(\log W\). The convex-region bound above gives a uniform Gaussian
tail about \(t_0(a)\). Restoring the low factors costs at most
\(\rho_0^{-K}\) after normalization.
Define the proof-only profile center by replacing $q_{j,s}$ in
\eqref{eq:natural-native-center} with
$\sum_{i:u_i=H}\partial_jP_{i,s}$. Direct differentiation gives
\[
 (E_u^s)'(t;a)=\frac{v-1}{2v}
                    \{Q_{u,\beta,s,v,j}(t;a)-\theta_j\}.
\]
Its derivative is uniformly Lipschitz and is zero at $t_0$;
$(v-1)/(2v)$ is bounded away from zero. Integrate the normalized
fiber tail against the joint marginal of the conditioning record and profile, and add
\eqref{eq:policy-native-low-energy} and
\eqref{eq:policy-native-small-gain}. The exact replacement
\eqref{eq:policy-native-own-score} then yields, for large $D$,
\begin{equation}
 \Pr\{U_j=H,\ |Q^*_{\beta,s,v,j}-\theta_j|>A\mid E_j\}
 \le C e^{-cA^2}+C e^{-cD^2+C(D+1)}.
 \label{eq:policy-native-H-tail}
\end{equation}

\par\medskip\noindent\textbf{The protected low branch and bounded $D$.}
For a fixed profile let
\[
 C_u=\sum_iZ_i/w_i,\qquad
 W_Y=2\sum_iY_i-\sum_i\theta_i,\qquad
 W_C=2C_u-\sum_i\theta_i/w_i.
\]
Under its Gaussian reference, $(W_Y,W_C)$ is a centered Gaussian
pair independent of the public and future contrast vectors: the
weighted future level has zero covariance with every future
contrast. Action probabilities depend only on interim contrasts,
and selection only on sums of public and future contrasts. The pair
therefore retains its Gaussian law conditional on $(u,E_j)$ for
every $s$ and every cost CDF. For a low target the exact identity is
\begin{equation}
 L_j(v)-\theta_j
   =\frac{vW_C-W_Y}{v-1}
       -2\sum_{i\ne j:u_i=L}(Z_i-\theta_i/2).
 \label{eq:policy-native-L-identity}
\end{equation}
Given \((Y,u,E_j)\), the Gaussian radius comparison bounds the whitened future residual about \(x^*(Y)\)
by \(\chi_K\). On the low-target event in \eqref{eq:policy-native-good} each other low unit has
zero projection multiplier, so its error in the sum is its projection
residual. A union bound with the protected Gaussian term gives
\begin{equation}
 \Pr\{U_j=L,\ |L_j(v)-\theta_j|>A\mid E_j\}
 \le C e^{-cA^2}+C e^{-cD^2+C(D+1)}.
 \label{eq:policy-native-L-tail}
\end{equation}

The all-low component also supplies a lower bound directly in terms of \(D\)
\begin{equation}
 p_j\ge\rho_0^K \Pr\{N(\theta,2I_K)\in W_j\}
     \ge c_K(1+D)^{-K}e^{-D^2/4}.
 \label{eq:policy-native-Gaussian-floor}
\end{equation}
For the last bound, integrate an interior ball of radius
$c_K/(1+D)$ next to the Euclidean winner projection; its distance
from $\theta$ is at most $D+C_K/(1+D)$.
For every action profile, with $c_v=2/(v-1)$, there is also the
unselected exact identity
\[
 L_j(v)-\theta_j
 =(2+c_v)\sqrt{w_j}\zeta_j
       +c_v\sum_{i\ne j}\sqrt{w_i}\zeta_i
       -c_v\sum_i\epsilon_i.
\]
Conditional on publics and actions the future term has uniformly bounded
Gaussian variance; the public term has a Gaussian marginal. A union bound
therefore gives \(Ce^{-c_0A^2}\) before selection.

\paragraph*{Selecting a center and widening for calibration}
Use
\[
 m_{\eta,j}=\begin{cases}
 L_j(v),& S<-\sqrt{1+d_j(Y)},\\
 Q^*_{\eta,j},& S\ge-\sqrt{1+d_j(Y)},
 \end{cases}
 \qquad S=\sum_i(X_i-2Y_i),\quad d_j=\max_iY_i-Y_j.
\]
The square-root rule suffices at fixed confidence. Put
\(B_u=(vW_C-W_Y)/2\), using the two protected levels above, and let
\(x^*(Y)\) be the conditional future projection onto \(W_j\) in the
metric with weights \(1/w_i\). With
\(\mu_i^*=(x_i^*(Y)-Y_i-\theta_i/2)/w_i\) and
\(r_i=(X_i-x_i^*(Y))/\sqrt{w_i}\), direct substitution gives
\[
 S=B_u-(v-1)\sum_{i:u_i=L}(Z_i-\theta_i/2).
\]
Conditional on \(u,E_j\), \(B_u\) has a centered Gaussian law of bounded
variance. Conditional on \(Y,u,E_j\), \(\|r\|\) is bounded in law by
\(\chi_3\). If the target is high, every low action is a rival, so its
\(\mu_i^*\le0\). Hence \(S\ge B_u-(v-1)\sqrt K\|r\|\); on the low-energy
event \(d_j\ge c_HD\). Thus the high branch is chosen except with
conditional probability at most \(Ce^{-cD}+\Pr(\mathcal G^c\mid E_j)\)
on the high-action part of \(E_j\).

On \(\mathcal G=\{E_U\le J+\delta D^2\}\), with \(\delta\le 1/8\),
we have \(\|Y-\theta/2\|\le \sqrt{3/4}D\). The projection conditions
give \(D\le\|\theta-x^*(Y)\|\le\sqrt{3/4}D+\bar v\sqrt2\mu_j^*\).
Thus \(\mu_j^*\ge c_\nu D\). On the low-action part of \(\mathcal G\),
all other low multipliers are zero by \eqref{eq:policy-native-good};
therefore \(S\le-c_\nu(v-1)D+B_u+C\|r\|\).
Also \(d_j\le h_j/2+2\|Y-\theta/2\|\le CD\) on \(\mathcal G\).
The low branch is consequently chosen except with conditional
probability \(Ce^{-cD^2}+\Pr(\mathcal G^c\mid E_j)\) on the low-action
part. Here both error probabilities are joint with the indicated
action, given \(E_j\). Both tend uniformly to zero by
\eqref{eq:policy-native-low-energy}.

For \(D\) large the action-specific tails
\eqref{eq:policy-native-H-tail} and \eqref{eq:policy-native-L-tail}
and these choice bounds give uniform tightness of \(m_{\eta,j}-\theta_j\)
given \(E_j\). For bounded \(D\) the all-low floor
\eqref{eq:policy-native-Gaussian-floor} is positive uniformly and both
uncorrected center errors have Gaussian tails before selection up to a
bounded offset. For the high branch this follows from
\[
 Q^*_{\eta,j}-\theta_j=
   \frac{2(v\epsilon_j-\sqrt{w_j}\zeta_j+v\beta q_{j,3}(Y))}{v-1},
 \qquad |q_{j,3}|\le d_j/3.
\]
The corresponding unselected identity for \(L_j(v)\) is above.
This proves that one fixed radius \(A_\alpha\) suffices for conditional
error at most \(\alpha/2\). A singleton mechanism gives fixed width.

To handle an unknown mechanism use the independent reference
rectangle \(\widehat{\mathcal E}_R\) above with error at most \(\alpha/2\)
and mean diameter \(O((R+1)^{-1/2})\). Enclose the image of the rectangle
under \(m_{\eta,j}\) in an interval, enlarged on both sides by \(A_\alpha\).
A union bound and independence of the reference data from \(E_j\) give
honesty. The branch decision is independent of the candidate mechanism.
Differentiating the two centers in \((\beta,v)\), and using
\(|q_{j,3}|\le d_j/3\) and \(v\ge v_->1\), bounds the Lipschitz constant
of either branch by
\[
 \mathcal L=C\{1+d_j(Y)+|X_j-2Y_j|+|S|\}.
\]
Put \(V_0=\|Y-\theta/2\|+\|Z-\theta/2\|\). Conditional on the public
scores and actions, the future vector has Gaussian tails about its
mean with variances at most \(v_+\). Hence \(V_0\) has a Gaussian upper
tail before conditioning. Dividing by
\eqref{eq:policy-native-Gaussian-floor} gives
\(\Pr(V_0>t\mid E_j)\le\min(1,C(1+D)^K e^{D^2/4-ct^2})\).
For \(t\ge C'(1+D)\) with \(C'\) large this is bounded by
\(Ce^{-ct^2/2}\) with adjusted constants. Integration gives
\(\mathbb E(V_0\mid E_j)\le C(1+D)\).
Since \(X_i-2Y_i=Z_i-Y_i\) and \(d_j\le h_j/2+2V_0\),
\(\mathbb E(\mathcal L\mid E_j)\le C(1+h_j)\).
Conditional on \(E_j\), the expected product of this envelope and the
diameter factors by independence. Thus the interval has expected
length at most \(C(1+h_j/\sqrt{R+1})\).

\paragraph*{A coarse residual scale}
Put \(r=x-2y\) and \(R_c=\|P_Kr\|\). This feature is measurable
from coarse records. We first show that \(R_c>0\) at every global
macro minimum with \(D>0\), for \(K\ge3\).
Write \(\mu_i=(x_i-y_i-\theta_i/2)/w_i\) and
\(g_i=\partial_i\sum_{k:u_k=H}F_k\). Public differentiation and
common translation give
\[
 \partial_{y_i}E_u=-r_i+(w_i-1)\mu_i+\beta g_i,
 \qquad \sum_i g_i=0.
\]
Suppose \(r=c\mathbf1\). Since \(x_j\ge x_i\), the selected unit
is a public maximum. the geometry at the macro minima
therefore gives \(u_j=L\) and \(x_j>x_i\) for every other L unit.
Their future multipliers vanish, whereas
\(\mu_j=\nu>0\) by \eqref{eq:policy-native-flux}. Hence
\(\sum_{i:u_i=H}\mu_i=-\nu\). Common public translation is a
two-sided feasible motion, so its stationarity gives
\[
 0=-Kc-(v-1)\nu,\qquad c<0.
\]
Every final-score tie is also a public tie. There is at least one
such rival, since otherwise all rival multipliers vanish. If at
least three units share the public maximum, changing the selected
L to H retains the triple-max support, adds zero forecast energy,
and saves \((v-1)\nu^2/(2v)>0\) in Gaussian energy, a contradiction.
Thus exactly two units are at the public maximum: the selected L
and one H. A lower H has zero future multiplier and strictly positive
\(F_i\); changing it to L preserves the selected L leader and
strictly lowers energy. All remaining units are consequently L.
The sole H is a public maximum, so its rate and gradient are zero.
Since \(K\ge3\), a remaining L unit has a locally free public
coordinate. Its stationarity is \(0=-r_i=-c\), a contradiction.

If no coordinate is pruned, compactness and
the compact localization argument now give \(R_c\ge c_KD\) on a
sufficiently low-energy event for all large \(D\). A pruned core
needs a separate argument, because its size may be two. For any
core \(I\) of size at least two, the feature
\[
 \psi_I=\|P_{|I|+1}(r_I,0)\|
\]
is positive at every normalized global core minimum. Otherwise
\(r_I=0\); the selected unit is again a public maximum and L,
all other L multipliers vanish, and common public stationarity
would give \(0=-(v-1)\nu\). This is impossible. A one-unit core
cannot occur because pruning preserves \(D>0\).

Finitely many compact cores give a common positive low-energy lower
bound for \(\psi_I\). On \(E_U\le J+\delta D^2\), a deleted unit has
\(Y_k<-(c_2/2-1)D\), whereas \(Y_j\ge-D\) at \(\theta_j=0\). It cannot
supply a low leader or a near-tied top triple for large \(D\). Thus the
retained core is within the fixed rounding distance of its support.
The bound preceding \eqref{eq:policy-native-normalizer} gives core energy
at least \(J-C_K(D+1)\), so the deleted Gaussian energies sum to at most
\(\delta D^2+C_K(D+1)\) and each deleted \(r_k/D\) is
\(O_K(\sqrt\delta+D^{-1/2})\). Centering on all coordinates dominates
centering on the core and one deleted coordinate by minimization over
the common level. First take \(\delta\) small, then \(D\) large; the
\(\psi_I\) margin gives \(R_c\ge c_KD\), including at profile crossings.

To make the coarse radius uniform in \(\alpha\), let
\(z_\alpha=\sqrt{\log(e/\alpha)}\). For \(D\ge C_0 z_\alpha\),
choose \(C_0\) so the low-energy complement in
\eqref{eq:policy-native-low-energy} has probability at most
\(\alpha/2\) given \(E_j\). On the low-energy event,
\(R_c\ge c_KD\) and the two Gaussian deviations in the energy
give \(|X_j-\theta_j|\le CD\). For \(D<C_0z_\alpha\), divide
the unselected tail \(Ce^{-cx^2}\) for \(|X_j-\theta_j|\) by
the winner floor in \eqref{eq:policy-native-Gaussian-floor}.
At \(x=C_1 z_\alpha\) the quotient is at most \(\alpha/2\) for
sufficiently large \(C_1\). Thus \(X_j\pm C_2(R_c+z_\alpha)\)
covers given the winner label, uniformly over qualities and
mechanisms. Since \(X-2Y=Z-Y\) cancels the qualities,
\(R_c\le V_0\), and the conditional moment bound on \(V_0\) gives
conditional expected length \(O(z_\alpha+h_j)\).

\subsection{Two lower bounds at the same truth}
\label{app:record-lower}
For all three lower bounds we can give the statistician the evaluation
action profile. A bound for this richer experiment therefore applies
also when the actions are hidden. References and any independent
randomization are appended to the winner-conditioned evaluation law.

\paragraph*{A constant lower bound}
Compare \(\theta\) and \(\theta+t\mathbf1\) at the same mechanism.
Conditional on the profile and both stage contrast vectors, the
interim mean and the inverse-variance-weighted second-stage mean are
independent Gaussians with variances \(1/K\) and \(1/\sum_i w_i^{-1}\).
Indeed, each mean is Gaussian and has zero covariance with the
respective stage contrasts under the profile Gaussian density.
Multiplying by the action weights and the winner indicator depends
only on the contrasts. Both means increase by \(t/2\) under the shift,
and the distribution of the profile and contrasts stays fixed,
including after conditioning on \(E_j\). The conditional KL divergence
is therefore at most \(t^2 K/4\), from the sum of the two Gaussian KL
terms \(t^2(K+\sum_i w_i^{-1})/8\) at each profile. References have
the same law. Pinsker's inequality gives TV at most \(|t|\sqrt{K/8}\).

We use the following direct consequence of honesty for this comparison
and the two below. If the selected observation law of an alternative
is within TV \((1-\alpha)/2\) of the base law, its target is included
with probability at least \((1-\alpha)/2\) at the base. If the alternative
targets fill an interval of length \(\ell\), integration over that
interval (Tonelli's theorem) gives conditional expected measure at
least \(\ell(1-\alpha)/2\) at the base. This holds for every measurable
confidence set with the specified global coverage. The common shifts
with sufficiently small \(|t|\) give a constant bound at every truth.

\paragraph*{A common selected configuration}
For the two remaining comparisons write \(\eta=(\beta,s,v)\). We use
\(s=v=3\) and \(\beta\) in a neighborhood of \(1/2\). We display the
strict inequalities on a box around this point so the uniform margins
are explicit. In the computations below \(P_{i,s}\), the support
\(\mathcal D_u\), and the energy \(E_u^s\) denote the respective formulas
above with forecast variance \(s\). The fixed-\(s\) forecast, support,
and rounding bounds used here apply throughout \(s\in[2.9,3.1]\) as
shown above. We only use the recovery bounds at \(s=3\).

\emph{A parameter-independent upset configuration.}
We first take $K=3$.  Put
\[
 r_0=\frac{48}{203},\quad R_0=2-3r_0=\frac{262}{203},\quad
 D_v=v-1,\quad a_\eta=\frac{\beta}{1+2s},\quad c_\eta=r_0+a_\eta,
\]
where $\eta=(\beta,s,v)$, and define
\begin{equation}
 \begin{split}
 m_1&=1-r_0-\frac{v(2c_\eta+R_0)}{D_v},\\
 m_2&=-r_0+\frac{2vc_\eta}{D_v},\qquad
 m_3=-r_0+\frac{R_0}{D_v},\qquad
 \theta^{\rm pol}_{h,\eta}=2h(m_1,m_2,m_3).
 \end{split}
 \label{eq:policy-quality-path}
\end{equation}
The constant \(r_0\) makes
\((m_2-m_3)/(m_2-m_1)=1/10\) at \((\beta,s,v)=(1/2,3,3)\), so the
path includes the shape \((-1,0,-1/10)\) up to translation and
scale. Indeed, at that mechanism the ratio equation reduces to
\(48(r_0+1/14)-13(2-3r_0)+2=0\).
Then \(m_1+m_2+m_3=-1\), and the common macro configuration is
\[
 y_0=(-1,0,0),\qquad x_0=(-r_0,-r_0,-r_0).
\]
It is realized by the HHL profile with the third unit the public
leader.  For the forecast rate write
\[
 P_{i,s}(y)=\inf_z\left\{\frac{(z-y_i)^2}{2s}
                  +\frac12\sum_{k\ne i}(y_k-z)_+^2\right\}.
\]
It is convex and continuously differentiable. At $y_0$ its value and
gradient are
\[
 \beta P_{1,s}=a_\eta,\qquad
 \beta\nabla P_{1,s}=(-2a_\eta,a_\eta,a_\eta).
\]
In contrast, $P_{2,s}$ and $P_{3,s}$ and their
gradients vanish.  Thus
\begin{equation}
 \beta P_{1,s}(y)\ge
 (-2a_\eta,a_\eta,a_\eta)^\top y-a_\eta.
 \label{eq:policy-supporting-forecast}
\end{equation}
For HHL the public gradient is \((0,-c_\eta,c_\eta)\) and the winner
multipliers \(2c_\eta/D_v,R_0/D_v\) are positive. Thus the common point
minimizes the energy on the low-third-led winner cone. Strict quadratic
convexity of its Gaussian part and convexity of the forecast rates give
uniqueness and a quadratic exterior gap. Write \(J_\eta\) for its
\(h^2\)-scale energy.

\emph{All competing profiles.}
The following bounds hold throughout the closed parameter box:
\begin{equation}
 \begin{gathered}
 .23<r_0<.24,\qquad 1.25<R_0<1.3,\\
 \frac1{24}\le a_\eta\le\frac7{68}<.11,\quad
 \frac5{18}<c_\eta<\frac{17}{50},\\
 1.9\le D_v\le2.1,\quad m_1<0<m_2,m_3.
 \end{gathered}
 \label{eq:policy-path-bounds}
\end{equation}
In a Gaussian-plus-affine relaxation, let
$b_i$ be the public gradients at the common point, let $q_0$ be the
derivative of a common final-score displacement, and let $w_i$ be the
future variances.  Set $A_w=\sum_i(1+w_i)^{-1}$.  Minimizing over public
displacements and a common final displacement gives
\begin{equation}
 \begin{gathered}
 u_i=\frac{z-w_i b_i}{1+w_i},\qquad
 z=-\frac{q_0+\sum_i b_i/(1+w_i)}{A_w},\\
 \mathcal D=\frac12\left\{\sum_i\frac{w_i b_i^2}{1+w_i}
      +\frac{(q_0+\sum_i b_i/(1+w_i))^2}{A_w}\right\}.
 \end{gathered}
 \label{eq:policy-gaussian-elimination}
\end{equation}
For this to be a global winner-constrained relaxation, the two rival
final-score gradients must be nonpositive.  They are checked below.

For HLL, replace the first forecast rate by
\eqref{eq:policy-supporting-forecast}.  The excess at the common point
is $2vc_\eta^2/D_v$, the public gradients are $(0,c_\eta,c_\eta)$,
and $q_0=-2c_\eta$.  Formula
\eqref{eq:policy-gaussian-elimination} gives
$z=c_\eta(v+1)/(v+2)<c_\eta$.  The rival gradients are
\[
 -\frac{2vc_\eta}{D_v}+\frac{z+c_\eta}{2}<0,
 \qquad -\frac{R_0}{D_v}+\frac{z+c_\eta}{2}<0.
\]
The relaxed minimum therefore exceeds $J_\eta$ by at least
\begin{equation}
 c_\eta^2\left\{\frac{2v}{D_v}
                   -\frac{2v+3}{2(v+2)}\right\}>c_\eta^2.
 \label{eq:policy-HLL-gap}
\end{equation}
For HLH, also discard the nonnegative third forecast rate.
The excess is $2vc_\eta^2/D_v-R_0^2/(2vD_v)$, the public gradients
are $(0,c_\eta,c_\eta-R_0/v)$, and $q_0=-2c_\eta+R_0/v$.
Writing $u=R_0/c_\eta$, excess minus the reduction in
\eqref{eq:policy-gaussian-elimination}, divided by $c_\eta^2$, is
\begin{equation}
 \frac{2v}{D_v}-\frac{u^2}{2vD_v}-\frac14
 -\frac{(v-u)^2}{2v(v+1)}
 -\frac{(3v+1-2u)^2}{4(v+1)(v+5)}.
 \label{eq:policy-HLH-reduction}
\end{equation}
Here $18/5<u<117/25$, so the last display is greater than
$59/20-2-1/4-3/20-1/12=7/15$.  Its common final displacement is
$z=\{(3v+1)c_\eta-2R_0\}/(v+5)<c_\eta$.  The first rival gradient
is again negative, and the other is bounded above by
\[
 -\frac{R_0}{vD_v}+\frac{2c_\eta}{v+1}<0,
\]
because $u>18/5>2vD_v/(v+1)$.  Hence this is a valid lower relaxation
over the whole winner cone.

If a public leader responds, its positive gain requires a bounded
public spread, uniformly for \(s\in[2.9,3.1]\), by the
forecast-support bound above. A macro configuration
led by a high unit therefore has a triple public tie.
Discarding costs and relaxing all future variances to $v$ gives
\[
 J_{\mathrm{tie}}=\frac{v+1}{2v}\sum_i(m_i+1/3)^2,
 \quad
 J_{\mathrm{tie}}-J_\eta
 =\frac13+a_\eta+
 \frac{2/3+2r_0-3r_0^2-R_0^2/D_v}{2v}>\frac13.
\]
The numerator's positive part is greater than $19/20$ and its final
subtracted term is less than $9/10$.  The signs in
\eqref{eq:policy-path-bounds} verify the winner projection.  The
physical rounding cost is $O(h)$ and does not remove this quadratic
gap.  This comparison includes HHH and all public-H-led sectors.

For every target-L profile, discard all costs and relax the two rival
variances to $v$, retaining target variance one.  The excess at the
common point is
\[
 \delta_0=\frac{v(2c_\eta+R_0)^2}{2D_v}
                -\frac{R_0^2}{2vD_v}-a_\eta>\frac{999}{500}.
\]
The gradients are
$(r_0-2,-r_0-2a_\eta,r_0-R_0/v)$ and
$q_0=2c_\eta+R_0+R_0/v$. After eliminating the interim scores,
the common final level is \(2(D_vm_1-2)/(v+5)<0\) by inverse-variance
weighting of the means \(2m_i\). Both rival means are positive,
so both winner constraints have strictly positive multipliers. Moreover
\[
 A_w=\frac{v+5}{2(v+1)}>\frac{49}{50},\quad
 q_0+\sum_i\frac{b_i}{1+w_i}
 =\frac{v(1+2a_\eta-r_0/2)+3-7r_0/2}{v+1}<\frac75.
\]
Using $b_1^2/2<8/5$,
$v(b_2^2+b_3^2)/(v+1)<1/5$, and the final squared term in
\eqref{eq:policy-gaussian-elimination} less than two gives
$\mathcal D<19/10$.  The target-L gap is consequently greater than
$49/500$.  These comparisons give the following gap on every competing sector:
\begin{equation}
 g_0=\frac7{15}\left(\frac5{18}\right)^2=\frac{35}{972}>0.
 \label{eq:policy-all-profile-gap}
\end{equation}

\hypertarget{proof.common-physical-density}{}%
\emph{Exact physical principal densities and their anchors.}
Use the same transformation at every parameter value:
\begin{equation}
 \begin{aligned}
 W&=(Y_1+h,Y_3,X_1+r_0h), &T&=h(Y_3-Y_2),\\
 L_{12}&=h(X_1-X_2), & L_{13}&=h(X_1-X_3).
 \end{aligned}
 \label{eq:policy-common-physical-map}
\end{equation}
Its Jacobian in the density transformation is $h^{-3}$.  Take the HHL
sector with $Y_3$ the public maximum and intersect it with a fixed
small ball of radius $\epsilon h$ around $(hy_0,hx_0)$.  On that ball
the first unit is a strict public trailer with both forecast rivals
active, the first unit is inactive in the other two forecasts, and
$G_{3,s}=0$.  The Gaussian orthant bound, applied to covariance
\[
 \begin{pmatrix}s+1&s\\s&s+1\end{pmatrix},
\]
gives $G_{1,s}e^{P_{1,s}}\le Ch^{-2}$ and its positive asymptotic
coefficient $A_s=(1+2s)^{3/2}/(2\pi)$ on transformed compacts.
The precision-weighted corner gaps have a uniform positive margin.
On fixed transformed compacts, removing label \(1\) changes each of
label \(2\)'s forecast probabilities by \(O(e^{-ch^2})\), by a
Gaussian comparison of their public gap. For \(d=Y_3-Y_2\),
the two-unit gain is
\(\bar\Phi(d/\sqrt{s+1})-\bar\Phi(d/\sqrt2)\).
Expanding at \(d=T/h\) gives
\[
 G_{2,s}=\gamma_sT/h\{1+o(1)\},\qquad
 \gamma_s=\phi(0)\{2^{-1/2}-(s+1)^{-1/2}\}>0,
\]
on compacts with \(T>0\). On the full principal ball, at \(d=0\)
label \(2\) is a public leader with spread of order \(h\), so its
signed gain is nonpositive by the
same forecast-support bound.
The Gaussian forecast has uniformly bounded score derivatives, so
\(G_{2,s}\le Cd\) for \(0\le d\le1\).
Here \(P_{2,s}=d^2/\{2(s+1)\}\) since label \(1\) is inactive.
For \(d>1\) use \(G_{2,s}e^{P_{2,s}}\le1\) by
\eqref{eq:policy-native-projection}. Thus
\(\zeta=hG_{2,s}e^{P_{2,s}}\le CT\) throughout.
The logarithmic bounds below apply wherever \(G_{2,s}>0\).
On its complement the HHL high-factor density is zero; all weighted
bounds there are extended by zero, including at $T=0$.

After extraction of the exponential minimum, the Gaussian quadratic
form on the tangent variables is
\[
 \begin{split}
 \mathcal H_\eta(W)={}&W_1^2+2W_2^2
       +(W_3-W_1)^2/v+(W_3-W_2)^2/v+(W_3-W_2)^2\\
       &+\frac{2\beta}{1+2s}(W_2-W_1)^2.
 \end{split}
\]
It is uniformly positive definite. The fast rates are
\(2c_\eta/D_v,R_0/D_v,c_\eta\), uniformly positive.
For power responses let \(N_{h,\eta}^{\rm pol}g_{h,\eta}^{\rm pol}\)
be the image density of the HHL submeasure on the principal ball,
with
\[
 N_{h,\eta}^{\rm pol}=(2\pi)^{-3}v^{-1}
       (A_s\gamma_s)^\beta h^{-3-3\beta}e^{-h^2J_\eta}.
\]
The corner and near-tie expansions give convergence of
\(g_{h,\eta}^{\rm pol}\), uniformly on positive compacts, to
\begin{equation}
 k_\eta(W,L_{12},L_{13},T)=
 T^\beta\exp\left\{-\tfrac12\mathcal H_\eta(W)
  -\frac{2c_\eta}{D_v}L_{12}
  -\frac{R_0}{D_v}L_{13}-c_\eta T\right\}.
 \label{eq:policy-principal-power-kernel}
\end{equation}
After factoring out the exponential minimum, the strong convexity
remainder controls \(\|W\|^2\) and the three linear terms control
\(L_{12}+L_{13}+T\). The gain bounds thus give
\(g_{h,\eta}^{\rm pol}\le
 C\zeta^\beta e^{-c(\|W\|^2+L_{12}+L_{13}+T)}\)
on the positive fast support, with \(\zeta\le CT\). The functions
are zero off this support.

On the principal sector the omitted complement has negligible mass on
the scale \(N_{h,\eta}^{\rm pol}\), uniformly in the parameters used
here. In detail, the competing sectors have minima at least
\(h^2(J_\eta+g_0)\), and the exterior of the principal ball has a
strict quadratic gap by strong convexity on the third-led cone.
Rounding an actual positive-weight point to its macro support costs
\(O(h+1)\) when its energy is \(O(h^2)\). At larger energies the
strong-convexity envelope applies directly. On each enlarged support
polyhedron, the integral above an energy gap is bounded by a constant
times the exponential of its minimum times an exponential in the
negative gap. This follows from the quadratic lower bound about the
constrained minimizer, or by retaining half of its excess energy in
the integral. For the principal exterior one can use that same
quadratic bound about its macro minimizer. Thus for some \(c>0\) the
total omitted mass is at most \(C\exp\{-h^2(J_\eta+c)+Ch\}\)
after decreasing \(c\). Its ratio to \(N_{h,\eta}^{\rm pol}\) tends to
zero.

The principal densities converge in \(L^1\) after scaling, uniformly
on closed parameter subintervals of the box. Indeed the positive
orthant compacts exhaust the support, and the polynomial times
exponential envelope from the gain calculation has an integrable
majorant independent of those parameters. Their limiting integrals
are bounded below by restricting to one compact box strictly inside
the support. Normalization thus gives convergence in TV for the
complete winner-conditioned law, with probability tending to one
on profile HHL. Differentiating the limiting density, the log derivative
in \(\beta\) at fixed \(s=v=3\) is bounded by
\(C(1+|\log T|+\|W\|^2+L_{12}+L_{13}+T)\). The product of this bound
and the density has an integrable uniform majorant. Differentiation and
the positive bound on the integral give
\[
 {\rm TV}(Q_{h,\beta},Q_{h,1/2})\le C|\beta-1/2|+o(1)
\]
for the complete selected evaluation laws in the parameter-independent
coordinates, including the actions. The \(o(1)\) is uniform.

\paragraph*{Learning the mechanism with full records}
Reparameterize the preceding path so it passes through the stated truth
at shortfall \(h\). Put \(k=87/565\), and take
\[
 \theta_{h,\beta}
   =h(-1-k(\beta-1/2),\, k(\beta-1/2),\, -1/10).
\]
In the preceding calculation replace the scale by \(\Delta h\) with
\(\Delta=203/1130\), and translate the quality vector by \(2qh\mathbf1\)
with \(q=-279/2260\). Direct substitution into
\eqref{eq:policy-quality-path} gives \(\theta_{h,\beta}\); the same
shift adds \(qh\) to \(Y\) and \(2qh\) to \(X\). The resulting TV bound
is unchanged, since this transformation is independent of \(\beta\).
The reference KL bound \eqref{eq:nat-cal-kl} with \(v\) held fixed
and Pinsker yield TV at most \(C\sqrt R|\beta-1/2|\) for the reference
product. The two experiments are independent even after conditioning
on the evaluation winner. The TV of their joint law is bounded by the
sum of the two bounds. Take a one-sided segment into the exponent
interval of width \(b/\sqrt{R+1}\), with \(b>0\) small enough to stay in
the neighborhood above and give joint TV at most \((1-\alpha)/2\)
for all large \(h\). The target \(\theta_{h,\beta,1}\) spans an interval
of length \(kbh/\sqrt{R+1}\). Integrating inclusion proves the
calibration lower bound.

\paragraph*{Deleting the interim level}
Set \(\theta_{h,u}=h(-1+u,5u/2,-1/10-2u)\) and take the mechanism
\((\beta,v)=(1/2,3)\). Put \(p=-137/452\), \(t=-327/1130\),
and retain \(q\) from above. The common point at \(u=0\) is
\((p,q,q)h,(t,t,t)h\). In the HHL subdensity at the alternative
substitute \(y=y'+uh\mathbf1/4\), with \(x\) fixed. This leaves the
recorded contrasts, the action factors and the winner event invariant.
Let \(W=(Y'_1-hp,Y'_3-hq,X_1-ht)\), \(S_{12}=h(X_1-X_2)\),
\(V=h(X_1-X_3)\) and \(T=h(Y'_3-Y'_2)\). The stage residuals
shift by \(uh(-1/4,-1,5/4)\) and \(uh(-3/4,-3/2,3/4)\),
respectively. Expanding their squares in the Gaussian energy yields
exactly
\[
 \begin{gathered}
 h^2\{J(u)-J(0)\}+u(S_{12}/2-3V/4+T/2),\\
 J(u)=(93225u^2-6780u+3946)/45200.
 \end{gathered}
\]
The tangent Gaussian quadratic is unchanged. In these rescaled
coordinates the fast rates at \(u=0\) are
\(a=c=25/452\), \(b=131/1130\), from the common-path rates multiplied
by \(\Delta\). They change to \(a+u/2,b-3u/4,c+u/2\).
For \(|u|\le u_0\) with \(u_0\) sufficiently small they are positive.
Strict competing-profile and exterior gaps persist: after translating
\(y\) back, the support cones are unchanged, energies are continuous
in \(u\), and the Gaussian quadratic is uniformly coercive on each
cone. Evaluating the minima along a bounded minimizing sequence
then gives continuity. On the principal cone, the exact displayed
energy increment and the positive rates preserve the tangent
minimizer and the quadratic exterior bound. The same gain bounds
and integrable envelope therefore give normalized TV convergence
uniformly in \(|u|\le u_0\) to the tangent normal times the shifted
exponential and gamma laws. The coarse projection in these coordinates
uses \(W_1-W_2\), \(W_3\), \(S_{12},V,T\) (plus fixed constants).
In particular its common translation is erased. Including the
profile changes the limiting law only by appending the fixed profile
HHL. Differentiating the normalized exponential and gamma densities
in their positive rates gives the selected coarse TV bound \(C|u|+o(1)\).
The reference distribution is exactly the same at every \(u\), for
every \(R\). Thus a sufficiently short fixed \(u\)-segment gives TV at
most \((1-\alpha)/2\) for large \(h\); its target image has length
proportional to \(h\).

Finally the base \(\theta=h(-1,0,-1/10)\) has both selected shortfall
and diameter \(h\). Set \(h=H\) in both comparisons. The alternatives
need only belong to the global honesty domain. For bounded \(H\) use
the common-shift bound at the same base. These lower bounds give all
three orders in \eqref{eq:natural-coarse-rate} at fixed confidence
at the common truth, and hence on both risk domains. The upper
bounds above hold on both domains and at that truth. In particular
they give the claimed four orders when one has the option of observing
evaluation actions, since the intervals can ignore those actions.

\bibliographystyle{imsart-nameyear}
\bibliography{references}
\end{document}